\documentclass[twocolumn, superscriptaddress, pra, amsmath,amssymb, aps, floatfix, 10pt, nofootinbib]{revtex4-2}

\usepackage{graphicx}
\usepackage{svg}
\usepackage{dcolumn}
\usepackage{bm}
\usepackage{dutchcal}
\usepackage[protrusion=true, expansion=true]{microtype}

\usepackage{braket}
\usepackage{bm,xcolor}
\usepackage{appendix}
\usepackage{amsmath}
\usepackage{amsfonts}
\usepackage{amssymb}
\usepackage{extarrows}
\usepackage{xfrac}
\usepackage{mathrsfs}

\usepackage{verbatim}

\usepackage{siunitx}
\newcommand{\kett}[1]{\left. \left| #1 \right\rangle \right\rangle}
\newcommand{\braa}[1]{\left\langle \left\langle   #1 \right| \right.}
\newcommand{\brakett}[3]{\left\langle\!\left\langle #1 \middle| #2 \middle| #3 \right\rangle\!\right\rangle}

\DeclareMathOperator{\Tr}{Tr}
\definecolor{navyblue}{rgb}{0.0, 0.0, 0.5}
\usepackage[colorlinks=true, breaklinks=false, linkcolor=navyblue, urlcolor=navyblue, citecolor=navyblue]{hyperref}

\begin{document}

\title{Density-enhanced entanglement protection in the strongly anharmonic continuously monitored Bose-Hubbard model}

\author{Gonzalo Martín-Vázquez}
\thanks{gmartin3@us.es}
\affiliation{Departamento de Física Aplicada II, Universidad de Sevilla, E-41012 Sevilla, Spain}

\date{\today}

\begin{abstract}
Understanding how coherence and entanglement survive in continuously monitored, non-equilibrium quantum systems is central to modern statistical physics. Although high excitation densities and environmental coupling conventionally induce classicality, whether macroscopic fillings in monitored bosonic lattices accelerate decoherence or shield quantum correlations remains open. Here, we study a strongly anharmonic one-dimensional Bose-Hubbard chain at macroscopic near homogeneous occupation by applying a non-Hermitian Schrieffer-Wolff transformation to the single-copy and replicated Liouvillians. This separates fast intra-subspace transport from slow, measurement-assisted leakage, stabilizing a long-lived prethermal window governed by an interacting hard-core boson model that maps at leading order via a Jordan-Wigner transformation onto continuously monitored spinless free fermions. We identify a selective Bose-enhancement mechanism: number-conserving density monitoring couples only to local fluctuations, keeping intra-subspace dephasing independent of the uniform background, while bosonic stimulation amplifies coherent hopping proportionally to the filling. This yields a sharp dynamical dichotomy: increasing the background filling either accelerates unconditional relaxation toward the maximally mixed state or leaves global decoherence bottlenecked at a fixed timescale, yet exponentially extends the logarithmic entanglement regime along conditioned trajectories. Physically, macroscopic filling shifts transport from Zeno diffusion to ballistic propagation, while the anharmonicity blockade prevents classical mean-field collapse and quantizes local fluctuations into non-Gaussian hard-core correlations.
\end{abstract}

\maketitle

\section{Introduction}
Understanding how entanglement, coherence, and relaxation behave in non-equilibrium quantum many-body systems is a central problem in statistical physics \cite{polkovnikov2011, dalessio2016}. In isolated systems, generic highly excited states obey the eigenstate thermalization hypothesis (ETH) \cite{deutsch1991, srednicki1994, rigol2008, abanin19}, generating volume-law entanglement in contrast to the area-law scaling of gapped ground states \cite{eisert10}. Coupling to an external environment \cite{breuer2007, Rivas2012}, however, yields a Lindblad master equation in which tracing over unobserved bath outcomes drives the unconditional density matrix toward a maximally mixed steady state \cite{daley2014, mingatti2018}, turning subsystem von Neumann entropy into classical statistical ignorance. Interestingly, when strong energetic constraints separate dynamical scales, this relaxation proceeds through long-lived metastable or prethermal regimes in decoherence-free subspaces before asymptotic equilibration \cite{macieszczak2016}.

Both macroscopic excitation densities and environmental coupling are typically associated with the emergence of classicality. In interacting bosonic lattices characterized by a nearest-neighbor hopping amplitude $J$ and an on-site interaction strength $U$, taking a macroscopic mean site occupation $N \gg 1$ at fixed mean-field interaction parameter $UN/J$ sends the effective Planck constant to zero as $1/N$, collapsing even isolated pure states onto classical nonlinear mean-field equations \cite{milburn1997, polkovnikov2003, hiller2006, graefe2007, chuchem2010, zibold2010, veksler2015}. Complementarily, stochastic unraveling \cite{wiseman2009, buric2011, daley2014} and quantum Darwinism \cite{zurek2009, brandao2015} show that a classicalized macroscopic bath acts as a continuous measuring apparatus projecting the system onto a pointer basis \cite{foti2019}. Interestingly, in the inverted, strongly anharmonic hierarchy $|U|/J \gg N \gg 1$, however, large on-site interactions prevent mean-field collapse and partition the spectrum into distinct anharmonicity subspaces \cite{mansikkamaki22, Busel2023}, although classicality can enter through continuous monitoring \cite{martinvazquez25}.

Conditioning on the environmental measurement record unravels Lindblad dynamics into stochastic pure-state trajectories, revealing measurement-induced phase transitions (MIPT) \cite{aharonov00, li2018, skinner2019, chan2019, Potter2022, fisher2023, liu2026}. Invisible in the unconditional density matrix, MIPT reflects the competition between unitary scrambling and quantum-Zeno localization \cite{facchi2008, li2018}, and can be viewed equivalently as an entanglement transition \cite{skinner2019, chan2019}, a purification and error-correction threshold \cite{gullans20, choi20, gullans21, kelly2025}, or replica-symmetry breaking in effective statistical models \cite{vasseur19, bao20, jian20, bao21, Jian2023}. Beyond foundational interest, MIPT conveys noisy intermediate-scale quantum (NISQ) fault-tolerance and communication limits \cite{preskill18, kelly22, liu2026}, classical tensor-network simulability \cite{vidal03, Orus19, doggen2022}, and feedback decoding \cite{iadecola22, ravindranath22, dehghani2023}, motivating trapped-ion and superconducting experiments \cite{Noel2022, Koh2023}. Whereas generic interacting circuits exhibit a sharp volume-to-area-law transition \cite{fisher2023}, monitored one-dimensional free fermions, initially thought to host a Berezinskii-Kosterlitz-Thouless (BKT) transition \cite{alberton2021, buchhold2021}, asymptotically localize into an area law beyond a crossover length that grows exponentially with the ratio of the hopping amplitude to the local monitoring rate \cite{poboiko2023, niederegger2026}. In strongly interacting systems where measurements break energy conservation and induce inter-subspace leakage \cite{martinvazquez25, Tolppanen2026}, such monitored behavior unfolds inside intermediate-time prethermal regimes \cite{sun2025}.

Despite progress in studying spin chains and free fermions, continuously monitored interacting bosonic lattices, exemplified by the one-dimensional Bose-Hubbard model \cite{fisher1989, cazalilla11, kordas2015}, remain largely unexplored at macroscopic fillings, where unbounded local Hilbert spaces and bosonic exchange alter the dynamics. Prior studies have centered on low-filling numerical regimes \cite{tang2020, fuji2020, goto2020, doggen2022, doggen2024}, unconditional dephasing \cite{poletti2012} or particle loss \cite{kordas2015, goto2020}, three-dimensional mean-field symmetry breaking \cite{tang2026}, semiclassical infinite-range or few-mode models \cite{delmonte2025, li2025}, post-selected free bosons \cite{komissarov2026}, or closed-system hole propagation atop uniform backgrounds \cite{halimeh2014, ribes2023, boesl2024}. Clarifying how macroscopic occupations reshape monitored bosonic dynamics is directly relevant to ultracold atoms in optical lattices \cite{bakr2009, sherson2010} and strongly anharmonic superconducting transmon arrays \cite{roushan2017, yan2019, ma19, martinvazquez23, guo2026}, where uniform excited subspaces are thermodynamically favored at intermediate temperatures \cite{gerbier2007, braun2013}, as well as multilevel gate-speedup protocols \cite{basyildiz2023, wang2025} and, phenomenologically, anharmonic biomolecular energy-transfer networks in noisy solvents \cite{abramavicius2009, pouthier2022, pouthier2003, caruso2009, zhang2019}.

\begin{figure*}[t]
    \centering
    \includegraphics[width=0.9\linewidth]{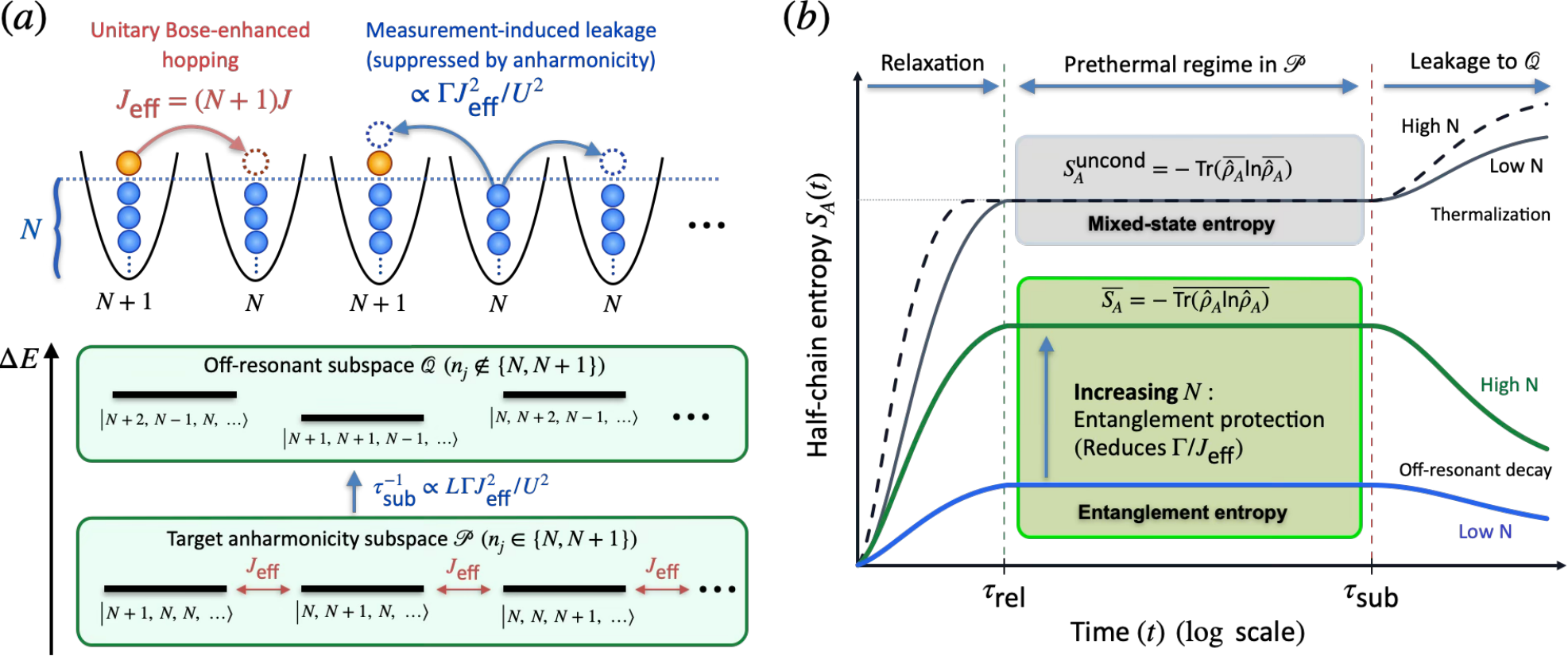}
    \caption{Schematic overview of prethermal entanglement protection in a continuously monitored, strongly anharmonic Bose-Hubbard chain. (a)~Top: A 1D lattice initialized with uniform background occupation $N$ per lattice site (blue) and excess excitations (amber) undergoes Bose-enhanced resonant hopping $J_{\textnormal{eff}} = (N+1)J$ between $n_j \in \{N, N+1\}$ configurations, whereas coherent transitions into bunched configurations are energetically blockaded by the on-site anharmonicity ($\sim |U|$). Continuous local occupation monitoring at rate $\Gamma$ (dephasing rate $\gamma_{\textnormal{deph}} = 2\Gamma$, independent of $N$) induces weak measurement-assisted transitions across this barrier at rate $\propto \Gamma J_{\textnormal{eff}}^2/U^2$ per bond. Bottom: Hilbert-space decomposition $\mathcal{H} = \mathcal{P} \oplus \mathcal{Q}$ into the target anharmonicity subspace $\mathcal{P}$ (governed by effective hard-core bosons and mapped onto monitored free fermions at first order) separated by $\Delta E \sim |U|, 2|U|, ...$ from off-resonant subspaces $\mathcal{Q}$, with slow inter-subspace leakage rate $\tau_{\textnormal{sub}}^{-1} \propto L\Gamma J_{\textnormal{eff}}^2/U^2$. (b)~Schematic time evolution of the half-chain entropy across the prethermal window $\tau_{\textnormal{rel}} \ll t \ll \tau_{\textnormal{sub}}$. The unconditional mixed-state entropy $S_A^{\textnormal{uncond}}(t) = S(\mathrm{Tr}_B \overline{\rho})$ saturates to the same $N$-independent classical plateau $S(\hat{\rho}_{\textnormal{qss}})$ for both low and high $N$ before rising toward full-space thermalization $S(\hat{\rho}_{\textnormal{ss}})$ at $t \gtrsim \tau_{\textnormal{sub}}$. In contrast, the conditional trajectory-averaged entanglement entropy $\overline{S_A}(t)$ exhibits strong $N$-dependent protection: increasing $N$ lowers the effective measurement ratio $\Gamma/J_{\textnormal{eff}}$, lifting the prethermal entanglement plateau well above the low-$N$ Zeno-localized regime until late-time leakage into $\mathcal{Q}$ induces off-resonant Zeno decay. Part of the vector schematic was generated programmatically using an SVG-producing Python script drafted with the assistance of Google Gemini (Gemini 4Hydrogen and 4Neon via Gemini Notebook; accessed November-December 2026), and subsequently reviewed, edited, and finalized by the authors in Keynote.}
    \label{fig:schematic}
\end{figure*}

In this work, we resolve analytically whether a uniform macroscopic background occupation $N$ per lattice site in a strongly anharmonic, continuously monitored one-dimensional Bose-Hubbard chain of length $L$ accelerates environmental collapse or shields trajectory-level entanglement. Applying a non-Hermitian Schrieffer-Wolff transformation \cite{reiter2012, starkov2023} to both the single-copy and replicated Liouvillians decouples fast intra-subspace transport from slow, measurement-assisted inter-subspace leakage \cite{martinvazquez25, Tolppanen2026}. This separation stabilizes a broad prethermal window governed by an effective hard-core boson model that reduces at leading order to continuously monitored spinless free fermions via a Jordan-Wigner transformation \cite{jordan1928, Rigol2005, kormos2014, poboiko2023, niederegger2026}, while retaining its interacting hard-core boson structure once second-order finite-$|U|$ corrections become relevant. Because number-conserving local density monitoring at rate $\Gamma$ couples only to occupation fluctuations within the local states $\ket{N}$ and $\ket{N+1}$, the intra-subspace dephasing rate remains independent of $N$, while bosonic stimulation selectively enhances the effective hopping amplitude to $J_{\textnormal{eff}} = (N+1)J$. Contrasting the unconditional density matrix with conditioned trajectories \cite{bao20, bao21, zhou2023} exposes a sharp dichotomy (Fig.~\ref{fig:schematic}): increasing $N$ accelerates diffusive relaxation toward the intra-subspace quasi-steady state in long chains ($L \gg J_{\textnormal{eff}}/\Gamma$) or leaves the global decoherence time saturated on the scale $1/\Gamma$ in short chains ($L \ll J_{\textnormal{eff}}/\Gamma$), while reducing the effective dimensionless monitoring rate $\Gamma / J_{\textnormal{eff}}$ along individual trajectories and driving the logarithmic-to-area-law crossover length to grow exponentially with $J_{\textnormal{eff}}/\Gamma$ in the spinless free-fermion model.

The remainder of the paper is organized as follows. Section~\ref{sec:model} introduces the Bose-Hubbard model and derives the first- and second-order effective hard-core Hamiltonians above a uniform background $N$. Section~\ref{sec:averaged_monitoring} formulates continuous local density monitoring in the single-copy and four-fold replicated spaces and performs the non-Hermitian Liouvillian Schrieffer-Wolff transformation to isolate finite-$U$ corrections. Section~\ref{sec:quasi_steady_state} derives the intra-subspace relaxation $\tau_{\textnormal{rel}}$ and inter-subspace leakage $\tau_{\textnormal{sub}}$ timescales establishing the prethermal window $\tau_{\textnormal{rel}} \ll t \ll \tau_{\textnormal{sub}}$ and its length ceiling $L_{\max}$. Section~\ref{sec:hard_core_bosons_model} determines the hard-core and free-fermion validity bounds and maps the prethermal dynamics onto monitored free fermions to quantify entanglement protection. Finally, Sec.~\ref{sec:discussion} discusses experimental implementations, excited-subspace quantum information encoding, noisy biomolecular transport, and future directions.

\section{Effective intra-anharmonicity subspace dynamics}\label{sec:model}
To investigate highly excited states, we consider the one-dimensional Bose-Hubbard Hamiltonian on a chain of $L$ sites,
\begin{align}
\hat H
=&
\sum_{j=1}^L
\left[\omega_j \hat{n}_j + \frac{U_j}{2}\hat n_j(\hat n_j - \hat{I}) \right] \nonumber \\
&+\sum_{j=1}^{L-1}
J_{j,j+1} \left(\hat a_j^\dagger \hat a_{j+1}^{} + \hat a_j^{} \hat a_{j+1}^\dagger \right),
\label{H_BH}
\end{align}
where $\hat{a}_j$ is the bosonic annihilation operator at site $j$, $\hat{n}_j = \hat{a}_j^\dagger \hat{a}_j^{}$ is the local occupation number operator, $\omega_j$ is the on-site energy, $U_j$ is the local anharmonicity (interaction strength), and $J_{j,j+1}$ is the nearest-neighbor hopping amplitude. Because the total excitation number $\sum_{j=1}^L \hat{n}_j$ is conserved ($[\hat{H},\sum_{j=1}^L \hat{n}_j]=0$), the dynamics are restricted to a fixed excitation-number sector of the Hilbert space. Within each such sector, the eigenstates of the interaction operator further organize into orthogonal anharmonicity subspaces labeled by the eigenvalue of the total anharmonicity $\sum_{j=1}^L \frac{U_j}{2}\hat{n}_j(\hat{n}_j - \hat{I})$ \cite{mansikkamaki22, Busel2023}. In the regime of large on-site anharmonicity $|U|$, transitions between distinct anharmonicity subspaces are energetically suppressed, so the unitary dynamics remain predominantly confined to the initial subspace \cite{mansikkamaki22}. In the regime of large on-site anharmonicity $|U|$, transitions between different subspaces are energetically suppressed, so the dynamics is predominantly confined within a given initial subspace \cite{mansikkamaki22}. For the remainder of the paper, we set $\hbar=1$ and consider homogeneous parameters.

To isolate intra-subspace dynamics, we partition the Hamiltonian in Eq.~\eqref{H_BH} as $\hat{H} = \hat{H}_0 + \hat{V}_0 + \hat{V}_U$, with
\begin{align}
\hat{H}_0 &= \sum_{j=1}^L \left[\omega \hat{n}_j + \frac{U}{2}\hat{n}_j(\hat{n}_j - \hat{I})\right], \label{H_BH_H0} \\
\hat{V}_0 &= \sum_{j=1}^{L-1} J \left(\hat{a}_j^\dagger \hat{a}_{j+1}^{}\delta_{\hat{n}_j+1,\hat{n}_{j+1}} + \hat{a}_j^{} \hat{a}_{j+1}^\dagger \delta_{\hat{n}_j,\hat{n}_{j+1}+1}\right), \label{H_BH_V0} \\
\hat{V}_U &= \sum_{j=1}^{L-1} J \left[\hat{a}_j^\dagger \hat{a}_{j+1}^{}\left(1-\delta_{\hat{n}_j+1,\hat{n}_{j+1}}\right)  \right. \nonumber\\ 
&\phantom{\sum_{j=1}^{L-1} J [\hat{a}_j^\dagger \hat{a}_{j+1}^{}}+\left.\hat{a}_j^{} \hat{a}_{j+1}^\dagger \left(1-\delta_{\hat{n}_j,\hat{n}_{j+1}+1}\right)\right], \label{H_BH_VU}
\end{align}
where $\hat{V}_0$ generates hopping processes that preserve the anharmonicity subspace (and hence the local interaction energy), while $\hat{V}_U$ couples distinct subspaces. We decouple these sectors via a Schrieffer-Wolff transformation generated by an anti-Hermitian operator $\hat{S}$ ($\hat{S}^\dagger = -\hat{S}$), yielding $\hat{H}_{\textnormal{eff}} = e^{\hat{S}}\hat{H}e^{-\hat{S}}$ \cite{bravyi2011} (see Appendix~\ref{app:SW_transformation}). Crucially, bosonic creation and annihilation operators introduce occupation-dependent matrix elements, $\hat{a}_j^\dagger \hat{a}_{j+1}^{}\ket{N_j,N_{j+1}} = \sqrt{(N_j+1)N_{j+1}}\ket{N_j+1,N_{j+1}-1}$. For a fixed sum of local excitations $ N_j + N_{j+1}$, this Bose enhancement factor is maximized for homogeneous or near-homogeneous distributions, scaling linearly as $\sim N_j + N_{j+1}$, whereas concentrating all excitations on a single site yields a weaker scaling of $\sim \sqrt{N_j + N_{j+1}}$. 

We decompose the fixed-excitation Hilbert space $\mathcal{H}$ into orthogonal subspaces according to the unperturbed eigenspaces of $\hat{H}_0$,
\begin{align}
    \mathcal{H} = \mathcal{P} \oplus \mathcal{Q},
    \label{eq:H_PQ_decomposition}
\end{align}
where $\mathcal{P}$ denotes the target initial subspace and $\mathcal{Q}$ comprises all states separated from $\mathcal{P}$ by a large energy gap [Fig. \ref{fig:schematic}A, bottom]. Projecting the Schrieffer-Wolff-transformed effective Hamiltonian onto $\mathcal{P}$ isolates the intra-subspace dynamics; at leading (first) perturbative order in $\hat{V}$, this takes the form
\begin{align}
    \hat{H}^{(1)} = \hat{H}_0 + \hat{V}_0.
    \label{H_HC}
\end{align}
Because a locally balanced configuration $\ket{N,N}$ has no intra-subspace hopping channels ($\hat{V}_0\ket{N,N} = 0$, as moving a boson shifts the system to an adjacent subspace at energy cost $U$), the fastest and only non-trivial first-order dynamics within a uniform background of occupation $N$ arises for single excess excitations (or vacancies/holes) on top of the background, such as $\ket{N,N+1}$ [Fig. \ref{fig:schematic}A, top]. Identifying these excess excitations with effective hard-core bosonic operators $\hat{\alpha}_j^\dagger, \hat{\alpha}_j$ (with occupation $\hat{n}_j^\alpha = \hat{\alpha}_j^\dagger \hat{\alpha}_j$) gives
\begin{align}
    \hat{H}_{\textnormal{HC}}^{(1)}= J_{\textnormal{eff}}\sum_{j=1}^{L-1}(\hat{\alpha}_j^\dagger \hat{\alpha}_{j+1}^{}+\hat{\alpha}_j^{} \hat{\alpha}_{j+1}^{\dagger}),
    \label{eq:BH_HCB}
\end{align}
with the Bose-enhanced effective hopping amplitude $J_{\textnormal{eff}} = (N+1)J$. Subtracting the unperturbed background and conserved total-excitation energy shifts, the second-order effective Hamiltonian reads:
\begin{align}
\hat{H}_{\textnormal{HC}}^{(2)} =& J_{\textnormal{eff}}\sum_{j=1}^{L-1}(\hat{\alpha}_j^\dagger \hat{\alpha}_{j+1}^{}+\hat{\alpha}_j^{} \hat{\alpha}_{j+1}^{\dagger}) + \epsilon_{\textnormal{int}}^{(2)}\sum_{j=1}^{L-1}(\hat{n}_j^\alpha \hat{n}_{j+1}^\alpha) \nonumber \\
& + \epsilon_{\textnormal{tun}}^{(2)}\sum_{j=1}^{L-2}(\hat{\alpha}_j^\dagger \hat{n}_{j+1}^\alpha \hat{\alpha}_{j+2}^{} + \hat{\alpha}_j^{} \hat{n}_{j+1}^\alpha \hat{\alpha}_{j+2}^{\dagger})  \nonumber\\
&+J_{\textnormal{lr}}^{(2)}\sum_{j=1}^{L-2}[\hat{\alpha}_j^\dagger \hat{\alpha}_{j+2}^{} + \hat{\alpha}_j^{} \hat{\alpha}_{j+2}^{\dagger}] +E_b^{(2)}(\hat{n}_{1}^\alpha+\hat{n}_{L}^\alpha), \label{eq:BH_HCB_2order}
\end{align}
with the corresponding energy corrections and virtual hopping rates defined as:
\begin{align}
\epsilon_{\textnormal{int}}^{(2)}=& -(3N^2+6N+4)\left( \frac{J}{U}\right)J, \label{eq:BH_HCB_Eint}\\
\epsilon_{\textnormal{tun}}^{(2)}=& -2(N+1)\left( \frac{J}{U}\right)J, \label{eq:BH_HCB_Etunnel}\\
J_{\textnormal{lr}}^{(2)}=& -N(N+1)\left( \frac{J}{U}\right)J, \label{eq:BH_HCB_Jlr}\\
E_b^{(2)}=&-\frac{N(3N+2)}{2}\left( \frac{J}{U}\right)J. \label{eq:BH_HCB_Eb}
\end{align}
Here, $\epsilon_{\textnormal{int}}^{(2)}$ describes second-order density-density interactions arising from virtual excursions across nearest-neighbor bonds, specifically $\ket{N,N}\to\ket{N\pm 1,N\mp 1}$ and $\ket{N+1,N+1}\to\ket{N+2,N},\ket{N,N+2}$ (with gap $U$) together with $\ket{N,N+1}\to\ket{N-1,N+2}$ and $\ket{N+1,N}\to\ket{N+2,N-1}$ (with gap $2U$), which reduces at $N=0$ to the standard second-order virtual shift $-4J^2/U$ (analogous to bosonic superexchange in two-species lattices \cite{kuklov2003, duan2003}). In an open chain, the single-site contribution from summing over $L-1$ bonds leaves an uncompensated missing-bond shift $E_b^{(2)}$ exclusively at the two boundary sites $j=1$ and $j=L$ (which vanishes at $N=0$ and under periodic boundary conditions). Furthermore, two non-local propagation terms emerge: a density-assisted next-nearest-neighbor tunneling $\epsilon_{\textnormal{tun}}^{(2)}$ and a direct next-nearest-neighbor hopping $J_{\textnormal{lr}}^{(2)}$. Notably, $\epsilon_{\textnormal{int}}^{(2)}$, $E_b^{(2)}$, and $J_{\textnormal{lr}}^{(2)}$ scale quadratically with the background density ($\propto N^2$) at large $N$, whereas $\epsilon_{\textnormal{tun}}^{(2)}$ scales linearly.

In the limit $|U|/(NJ) \to \infty$, the system reduces to pure hard-core bosonic dynamics in Eq.~\eqref{eq:BH_HCB} with hopping amplified to $J_{\textnormal{eff}} = (N+1)J$; for finite but large $|U|/(NJ)$, these hard-core dynamics are dressed by the second-order corrections in Eq.~\eqref{eq:BH_HCB_2order}. Our mapping of intra-subspace excitations onto effective hard-core bosons (and fermions) on top of a uniform background connects to studies of holes and local excitations in Bose-Hubbard and related lattice models \cite{ribes2023,halimeh2014,boesl2024}. Unlike those settings, initializing near a homogeneous background of occupation $N$ Bose-enhances the intra-subspace hopping amplitude to $J_{\textnormal{eff}}$. Note also that Eqs.~\eqref{eq:BH_HCB_Eint}-\eqref{eq:BH_HCB_Eb} retain only the intra-subspace second-order terms; small, high-frequency virtual transitions into neighboring anharmonicity subspaces at the same order are suppressed in unitary evolution, though under frequent monitoring they can become relevant via projections to other anharmonicity subspaces \cite{martinvazquez25}.

\section{Averaged properties induced by continuous monitoring}\label{sec:averaged_monitoring}
Although the unitary dynamics is predominantly confined to the initial anharmonicity subspace, this description is perturbative \cite{mansikkamaki22}, and states outside the subspace are populated at higher orders in $NJ/U$. In the presence of continuous monitoring, local measurements can project the system onto these intermediate states and break the purely intra-subspace effective picture \cite{martinvazquez25, Tolppanen2026}. To capture how continuous measurements modify the dynamics in this regime, we formulate the evolution at the level of the density matrix and distinguish between two complementary descriptions: the unconditional master equation governing the ensemble-averaged state and the conditional trajectory statistics encoded in a replicated Hilbert space. Whereas the unconditional density matrix captures ensemble-averaged relaxation toward a maximally mixed state, where subsystem entropy reflects classical statistical ignorance arising from discarded measurement outcomes, the slowest-decaying eigenstate (the effective ground state) of the replicated Liouvillian governs the statistical properties of the ensemble of individual quantum trajectories \cite{bao20,bao21}.

\subsection{Density Matrix: the unconditional state}\label{sec:density_monitoring}
To describe the unconditional dynamics corresponding to the loss of measurement records to an unmonitored environment, we evaluate the evolution of the ensemble-averaged density matrix $\overline{\rho}(t)$, which obeys a Lindblad master equation driving eventual thermalization. Following Refs.~\cite{fuji2020, yamamoto2023, martinvazquez25}, we consider $\overline{\rho}(t)$ undergoing unitary evolution $\hat{U}(dt)=e^{-i\hat{H}dt}$ over an infinitesimal time step $dt$. During this interval, each lattice site is independently subjected to a projective local occupation measurement with Poisson probability $\Gamma dt$, where $\Gamma$ is the monitoring rate. These measurements are represented by local projectors $\hat{P}_{j,n}$ satisfying the completeness relation $\sum_{n=0}^{N_T} \hat{P}_{j,n}^\dagger \hat{P}_{j,n}=\hat{I}_j$ within a sector of $N_T$ conserved excitations (corresponding to an accessible local Hilbert-space dimension $N_T + 1$). Averaging over all measurement outcomes and lattice sites, the density matrix evolves over $dt$ as
\begin{align}
    &\overline{\rho}(t+dt)=(1-\Gamma dt)^L \hat{U}(dt)\overline{\rho}(t) \hat{U}^\dagger(dt) \nonumber \\
    &\qquad+(1-\Gamma dt)^{L-1} \Gamma dt  \sum_{j=1}^L \sum_{n=0}^{N_T} \hat{P}_{j,n}\hat{U}(dt)\overline{\rho}(t) \hat{U}^\dagger(dt) \hat{P}_{j,n}^\dagger \nonumber \\
    &\qquad+(1-\Gamma dt)^{L-2} (\Gamma dt)^2 \cdots  \nonumber \\
    &\phantom{\overline{\rho}(t+dt)}=\overline{\rho}(t)-dt L\Gamma \overline{\rho}(t)-idt [\hat{H}, \overline{\rho} (t)] \nonumber \\
    &\phantom{\overline{\rho}(t+dt)}\qquad+dt \Gamma   \sum_{j=1}^L \sum_{n=0}^{N_T} \hat{P}^{}_{j,n} \overline{\rho}(t) \hat{P}_{j,n}^\dagger+\mathcal{O}(dt^2).
    \label{eq:averaged_density_matrix_time_step}
\end{align}
Collecting terms to first order in $dt$ and taking the continuum limit $dt \to 0$ yields the Lindblad master equation
\begin{align}
    \frac{d\overline{\rho}(t)}{dt}=-i&[\hat{H}, \overline{\rho} (t) ]
- \Gamma\left( L\overline{\rho}(t) 
-   \sum_{j=1}^L \sum_{n=0}^{N_T} \hat{P}^{}_{j,n} \overline{\rho}(t) \hat{P}_{j,n}^\dagger\right).
    \label{eq:averaged_density_matrix_equation_1}
\end{align}
Because Eq.~\eqref{eq:averaged_density_matrix_equation_1} is linear in $\overline{\rho}$, it can be recast in vectorized form as $\frac{d}{dt}\kett{\overline{\rho}(t)}=-\mathcal{L} \kett{\overline{\rho}(t)}$, where $\mathcal{L}$ is the Liouvillian superoperator generating the completely positive, trace-preserving dynamical map \cite{macieszczak2016, mingatti2018}. Mapping the density matrix onto a state vector $\kett{\overline{\rho}(t)}$ in the doubled Hilbert space yields (for real symmetric $\hat{H}$ and $\hat{P}_{j,n}$)
\begin{align}
    \mathcal{L}\kett{\overline{\rho}} = \Bigg[ &i \sum_{r=1}^2 (-1)^{r+1} \hat{I}^{\otimes (r-1)}\otimes \hat{H} \otimes \hat{I}^{\otimes (2-r)} \nonumber \\
    &+ \Gamma \left(L\hat{I}^{\otimes 2} - \sum_{j=1}^L\sum_{n=0}^{N_T}\hat{P}_{j,n}^{\otimes 2}\right) \Bigg]\kett{\overline{\rho}}.
    \label{eq:Liouvillian_vectorized}
\end{align}
The asymptotic steady state of this open evolution corresponds to the right eigenstate of $\mathcal{L}$ with zero eigenvalue. For unconditional local number monitoring, this steady state is the maximally mixed state within the fixed total-excitation sector,
\begin{align}
    \hat{\rho}_{\textnormal{ss}}= \frac{1}{D_{N_T}}\hat{I}_{N_T}=\frac{1}{D_{N_T}} \sum_{\textbf{n} \in \mathcal{H}_{N_T}} \ket{\textbf{n}} \bra{\textbf{n}},
    \label{eq:averaged_density_steady_state}
\end{align}
where $\mathcal{H}_{N_T}$ denotes the $N_T$-excitation Hilbert space and $D_{N_T}$ is its dimension. Physically, $\hat{\rho}_{\textnormal{ss}}$ represents an infinite-temperature thermal state in which the unmonitored environment has completely erased all initial quantum coherences. The asymptotic relaxation rate toward equilibrium is governed by the Liouvillian gap $\Delta_{\mathcal{L}}$, i.e., the smallest nonzero real part among the eigenvalues of $\mathcal{L}$ \cite{mingatti2018, martinvazquez25}.

\subsection{Replicated density matrix: the conditional state}\label{sec:replicated_monitoring}
Because the unconditional density matrix $\overline{\rho}(t)$ averages linearly over all measurement outcomes, it captures only linear trajectory observables and relaxes to the featureless maximally mixed state $\hat{\rho}_{\textnormal{ss}}$, completely erasing measurement-induced entanglement. Probing the entanglement structure of individual quantum trajectories requires retaining the measurement record and averaging nonlinear functionals of each conditional trajectory state. In continuous-time Poissonian monitoring, every quantum trajectory is specified by two distinct stochastic ingredients \cite{poboiko2023}: (i) the classical spacetime schedule $\mathcal{T}$ of measurement events (drawn independently at rate $\Gamma$ per site with classical probability measure $P(\mathcal{T})$, whose expectation value we denote by $\mathbb{E}_{\mathcal{T}}[\cdots]$), and (ii) the sequence of quantum measurement outcomes $\mathbf{m}$ obtained at those spacetime points. Conditioned on a fixed schedule $\mathcal{T}$, interleaving unitary evolution with the projective operators $\hat{P}_{j,n}$ at the events in $\mathcal{T}$ generates the unnormalized conditional density matrix $\tilde{\rho}_{\mathbf{m}|\mathcal{T}}(t) = p_{\mathbf{m}|\mathcal{T}}\hat{\rho}_{\mathbf{m}|\mathcal{T}}(t)$, which encodes both the normalized trajectory state $\hat{\rho}_{\mathbf{m}|\mathcal{T}}(t)$ and its conditional Born probability $p_{\mathbf{m}|\mathcal{T}} = \Tr[\tilde{\rho}_{\mathbf{m}|\mathcal{T}}(t)]$. Nonlinear entanglement probes, such as the subsystem purity $\Tr_A(\hat{\rho}_{A,\mathbf{m}|\mathcal{T}}^2)$ or the von Neumann entanglement entropy $S_A^{(1)} = -\Tr_A(\hat{\rho}_{A,\mathbf{m}|\mathcal{T}} \log \hat{\rho}_{A,\mathbf{m}|\mathcal{T}})$ of the reduced state $\hat{\rho}_{A,\mathbf{m}|\mathcal{T}} = \Tr_B \hat{\rho}_{\mathbf{m}|\mathcal{T}}$, must therefore be evaluated along each trajectory $(\mathbf{m},\mathcal{T})$ prior to ensemble averaging.

To evaluate such nonlinear trajectory averages analytically, one employs the replica method, originally introduced in disordered statistical mechanics to compute quenched averages of the free energy $\overline{F[\xi]} = -k_B T\,\overline{\log Z[\xi]}$ over random couplings $\xi$ by averaging $R$ identical copies (replicas) of the partition function and recovering the logarithm via $\overline{\log Z} = \lim_{R\to 0}(\overline{Z^R}-1)/R$. In monitored quantum dynamics, the analogous construction acts on $R$ copies of the unnormalized state $\tilde{\rho}_{\mathbf{m}|\mathcal{T}}(t)$ \cite{zhou19, vasseur19, bao20, bao21, Jian2023, jian21b}. Because each trajectory is already weighted linearly by $p_{\mathbf{m}|\mathcal{T}} = \Tr[\tilde{\rho}_{\mathbf{m}|\mathcal{T}}]$, the physical Born-rule limit shifts from $R \to 0$ to $R \to 1$. In terms of $\tilde{\rho}_{A,\mathbf{m}|\mathcal{T}} = \Tr_B \tilde{\rho}_{\mathbf{m}|\mathcal{T}}$, the trajectory-averaged von Neumann entropy reads
\begin{align}
    \overline{S_A^{(1)}} &= -\mathbb{E}_{\mathcal{T}}\!\left[\sum_{\mathbf{m}} p_{\mathbf{m}|\mathcal{T}}\,\Tr_A\!\left(\hat{\rho}_{A,\mathbf{m}|\mathcal{T}}\log\hat{\rho}_{A,\mathbf{m}|\mathcal{T}}\right)\right] \nonumber \\
    &= \lim_{R \to 1} \frac{1}{1-R}\log \frac{\mathbb{E}_{\mathcal{T}}\!\left[\sum_{\mathbf{m}} \Tr_A\!\left(\tilde{\rho}_{A,\mathbf{m}|\mathcal{T}}^R\right)\right]}{\mathbb{E}_{\mathcal{T}}\!\left[\sum_{\mathbf{m}} \left(\Tr\,\tilde{\rho}_{\mathbf{m}|\mathcal{T}}\right)^R\right]},
    \label{eq:replica_von_neumann}
\end{align}
where the denominator cancels the classical Shannon entropy of the measurement outcomes in the $R \to 1$ limit, while for integer $R \ge 2$ the same ratio defines the $p_{\mathbf{m}|\mathcal{T}}^R$-weighted (annealed) $R$-th R\'enyi entropy (for example, $\tilde{S}_A^{(2)}$ at $R=2$ in Appendix~\ref{app:replica_formalism}).

Working with the unnormalized replicated state is also essential to obtain a linear equation of motion. Averaging $R$ copies of the normalized state directly under Born's rule, $\overline{\hat{\rho}(t)^{\otimes R}} = \mathbb{E}_{\mathcal{T}}\!\left[\sum_{\mathbf{m}} p_{\mathbf{m}|\mathcal{T}}\,\hat{\rho}_{\mathbf{m}|\mathcal{T}}(t)^{\otimes R}\right]$, introduces a nonlinear $1/p_{j,n}^{R-1}$ denominator in each jump channel because obtaining outcome $(j,n)$ produces $\hat{P}_{j,n}\hat{\rho}_{\text{traj}}\hat{P}_{j,n}^\dagger / p_{j,n}$ with probability $p_{j,n} = \Tr(\hat{P}_{j,n}\hat{\rho}_{\text{traj}}\hat{P}_{j,n}^\dagger)$. To eliminate this nonlinearity in continuous time, one averages linearly over the classical Poisson measurement schedule $\mathcal{T}$ (shared identically across all $R$ copies) while replicating only the conditional unnormalized quantum states \cite{bao20, bao21, poboiko2023}:
\begin{align}
    \tilde{\rho}^{(R)}(t) &\equiv \mathbb{E}_{\mathcal{T}}\!\left[\sum_{\mathbf{m}} \tilde{\rho}_{\mathbf{m}|\mathcal{T}}(t)^{\otimes R}\right] \nonumber \\
    &= \mathbb{E}_{\mathcal{T}}\!\left[\sum_{\mathbf{m}} p_{\mathbf{m}|\mathcal{T}}^R \, \hat{\rho}_{\mathbf{m}|\mathcal{T}}(t)^{\otimes R}\right],
\end{align}
which converts $R$-th-order trajectory functionals into linear expectation values on $\tilde{\rho}^{(R)}(t)$, at the cost of weighting each conditional outcome sequence by $p_{\mathbf{m}|\mathcal{T}}^R$ at fixed $\mathcal{T}$. (Replicating the classical Poisson measure $P(\mathcal{T})$ instead would scale the no-measurement and single-measurement weights over $dt$ as $(1-\Gamma dt)^{RL}$ and $(\Gamma dt)^R$, suppressing the jump term to $\mathcal{O}(dt^R)$ in the continuum limit.) While evaluating the full $R \to 1$ replica limit is generally analytically intractable, the $R=2$ operator $\tilde{\rho}^{(2)}(t) = \mathbb{E}_{\mathcal{T}}\!\left[\sum_{\mathbf{m}} p_{\mathbf{m}|\mathcal{T}}^2 \, \hat{\rho}_{\mathbf{m}|\mathcal{T}}(t) \otimes \hat{\rho}_{\mathbf{m}|\mathcal{T}}(t)\right]$ obeys an exact linear master-like evolution whose slowest-decaying eigenstate encodes trajectory-level correlations and entanglement, provided one carefully distinguishes genuine Born-rule ($R \to 1$) physics from finite-$R$ ($p_{\mathbf{m}|\mathcal{T}}^2$-weighting) bias (Sec.~\ref{sec:replicated_timescales} and Appendix~\ref{app:replica_formalism}).

An initially factorized product state $\tilde{\rho}^{(2)}(0) = \hat{\rho}(0) \otimes \hat{\rho}(0)$ becomes dynamically correlated across the two copies for $t > 0$ via the sum over shared measurement jumps. Over an infinitesimal interval $dt$, averaging linearly over the classical Poisson events in $[t, t+dt]$ updates $\tilde{\rho}^{(2)}(t)$ as
\begin{widetext}
\begin{align}
    \tilde{\rho}^{(2)}(t+dt) =& (1-\Gamma dt)^L \big(\hat{U}(dt)\otimes \hat{U}(dt)\big)\tilde{\rho}^{(2)}(t) \big(\hat{U}^\dagger(dt)\otimes \hat{U}^\dagger(dt)\big) \nonumber \\
    &+ (1-\Gamma dt)^{L-1} \Gamma dt \sum_{j=1}^L \sum_{n=0}^{N_T} \big(\hat{P}_{j,n}\otimes \hat{P}_{j,n}\big)\big(\hat{U}(dt)\otimes \hat{U}(dt)\big)\tilde{\rho}^{(2)}(t) \big(\hat{U}^\dagger(dt)\otimes \hat{U}^\dagger(dt)\big)\big(\hat{P}_{j,n}^\dagger\otimes \hat{P}_{j,n}^\dagger\big) \nonumber \\
    &+ (1-\Gamma dt)^{L-2} (\Gamma dt)^2 \cdots \nonumber \\
    =& \tilde{\rho}^{(2)}(t) - dt L\Gamma \tilde{\rho}^{(2)}(t) - idt \big[\hat{H}\otimes \hat{I} + \hat{I}\otimes \hat{H},\, \tilde{\rho}^{(2)}(t)\big] \nonumber \\
    &+ dt \Gamma \sum_{j=1}^L \sum_{n=0}^{N_T} \big(\hat{P}_{j,n}\otimes \hat{P}_{j,n}\big) \tilde{\rho}^{(2)}(t) \big(\hat{P}_{j,n}^\dagger\otimes \hat{P}_{j,n}^\dagger\big) + \mathcal{O}(dt^2).
    \label{averaged_replicated_matrix_time_step}
\end{align}
Taking the continuum limit $dt \to 0$ yields the linear master-like evolution equation
\begin{align}
    \frac{d\tilde{\rho}^{(2)}(t)}{dt} = & -i \big[\hat{H} \otimes \hat{I} + \hat{I} \otimes \hat{H},\, \tilde{\rho}^{(2)}(t)\big] - \Gamma\left( L\tilde{\rho}^{(2)}(t) - \sum_{j=1}^L \sum_{n=0}^{N_T} \big(\hat{P}_{j,n} \otimes \hat{P}_{j,n}\big) \tilde{\rho}^{(2)}(t) \big(\hat{P}_{j,n}^\dagger \otimes \hat{P}_{j,n}^\dagger\big)\right),
    \label{eq:averaged_replicated_matrix_equation}
\end{align}
\end{widetext}
which coincides with the continuous-time generator derived via a Suzuki-Trotter decomposition of the monitored Bose-Hubbard chain in Ref.~\cite{martinvazquez23}. Note that, unlike the unconditional Lindblad equation~\eqref{eq:averaged_density_matrix_equation_1}, Eq.~\eqref{eq:averaged_replicated_matrix_equation} is strictly non-trace-preserving: $\frac{d}{dt}\Tr\,\tilde{\rho}^{(2)}(t) = -\Gamma \sum_{j=1}^L \mathbb{E}_{\mathcal{T}}\!\left[\sum_{\mathbf{m}} p_{\mathbf{m}|\mathcal{T}}^2 \big(1 - \sum_{n=0}^{N_T} p_{j,n|\mathbf{m},\mathcal{T}}^2\big)\right] \le 0$, where $p_{j,n|\mathbf{m},\mathcal{T}} \equiv \Tr[\hat{P}_{j,n}\hat{\rho}_{\mathbf{m}|\mathcal{T}}(t)\hat{P}_{j,n}^\dagger]$ is the instantaneous conditional Born probability of outcome $n$ at site $j$ for trajectory $(\mathbf{m},\mathcal{T})$. Since $\sum_{n=0}^{N_T} p_{j,n|\mathbf{m},\mathcal{T}} = 1$, the inequality is strict whenever trajectories lack definite local occupations (i.e., for pure trajectories, whenever superpositions of distinct Fock states are present), reflecting the conditional $p_{\mathbf{m}|\mathcal{T}}^2$ weighting of the $R=2$ replica ensemble. Enforcing identical quantum jumps across both replicas ensures that the two copies collapse to the same state upon measurement, thereby excluding the classical Shannon entropy of the measurement outcomes when computing the second R\'enyi entropy \cite{zhou2023}. Vectorizing Eq.~\eqref{eq:averaged_replicated_matrix_equation} in the four-fold replicated Hilbert space gives $\frac{d}{dt}\kett{\tilde{\rho}^{(2)}(t)}=-\mathcal{L}^{(2)}\kett{\tilde{\rho}^{(2)}(t)}$, where the initially factorized state $\kett{\tilde{\rho}^{(2)}(0)} = \kett{\rho(0)} \otimes \kett{\rho(0)}$ evolves under the non-Hermitian replicated Liouvillian
\begin{align}
    \mathcal{L}^{(2)} \kett{\tilde{\rho}^{(2)}} = \Bigg[ &i \sum_{r=1}^4 (-1)^{r+1} \hat{I}^{\otimes (r-1)}\otimes \hat{H} \otimes \hat{I}^{\otimes (4-r)} \nonumber \\
    &+ \Gamma \left(L\hat{I}^{\otimes 4} - \sum_{j=1}^L\sum_{n=0}^{N_T}\hat{P}_{j,n}^{\otimes 4}\right) \Bigg]\kett{\tilde{\rho}^{(2)}}.
    \label{eq:Liouvillian_vectorized_replicated}
\end{align}

\subsection{Effective intra-subspace dynamics of the monitored system}\label{sec:perturbative_monitoring}
In contrast to the averaged density matrix, whose exact steady state is trivially given by Eq.~\eqref{eq:averaged_density_steady_state}, determining the slowest-decaying eigenstate (effective ground state) of Eq.~\eqref{eq:Liouvillian_vectorized_replicated} is analytically intractable in general cases. Nevertheless, we can extend the perturbative decoupling strategy of Sec.~\ref{sec:model} to isolate the dynamics within the initial anharmonicity subspace for both the unconditional and replicated descriptions. Because a non-Hermitian Schrieffer-Wolff (SW) transformation couples coherent Hamiltonian evolution with the dissipative measurement channels, we perform the transformation directly at the Liouvillian superoperator level. We decompose the general $R$-replica Liouvillian as $\mathcal{L}^{(R)}=i\mathcal{L}_{H_0}^{(R)}+i\mathcal{L}_{V_0}^{(R)}+i\mathcal{L}_{V_U}^{(R)}+\mathcal{L}_{M}^{(R)}$, with
\begin{align}
    \mathcal{L}_{H_0}^{(R)}=&\sum_{r=1}^{2R} (-1)^{r+1} \hat{I}^{\otimes (r-1)}\otimes \hat{H}_0 \otimes \hat{I}^{\otimes (2R-r)} \label{eq:L_H0}\\
    \mathcal{L}_{V_0}^{(R)}=&\sum_{r=1}^{2R} (-1)^{r+1} \hat{I}^{\otimes (r-1)}\otimes \hat{V}_0 \otimes \hat{I}^{\otimes (2R-r)} \label{eq:L_V0}\\
    \mathcal{L}_{V_U}^{(R)}=&\sum_{r=1}^{2R} (-1)^{r+1} \hat{I}^{\otimes (r-1)}\otimes \hat{V}_U \otimes \hat{I}^{\otimes (2R-r)} \label{eq:L_VU}\\
    \mathcal{L}_{M}^{(R)}=&\Gamma \left(L\hat{I}^{\otimes 2R}- \sum_{j=1}^L\sum_{n=0}^{N_T}(\hat{P}_{j,n})^{\otimes 2R}\right) \label{eq:L_M}
\end{align}
where $R$ denotes the number of replicas of the density matrix ($R=1$ corresponds to the unconditional Liouvillian $\mathcal{L} \equiv \mathcal{L}^{(1)}$, and $R=2$ to the two-replica generator $\mathcal{L}^{(2)}$). The SW-transformed Liouvillian is obtained via the rotation $\mathcal{L}_{\textnormal{SW}}^{(R)} = e^{\mathcal{S}^{(R)}} \mathcal{L}^{(R)} e^{-\mathcal{S}^{(R)}}$, expanding as
\begin{align}
\mathcal{L}_{\textnormal{SW}}^{(R)}= \mathcal{L}^{(R)}+[\mathcal{S}^{(R)},\mathcal{L}^{(R)}]+ \frac{1}{2!}[\mathcal{S}^{(R)},[\mathcal{S}^{(R)},\mathcal{L}^{(R)}]]+\cdots
\label{eq:L_SW}
\end{align}
Because the infinite-time steady state of the averaged density matrix is trivial, we focus hereafter on the $R=2$ replicated space, which serves as the minimal analytically tractable representative of the $R$-replica hierarchy governing trajectory-averaged nonlinear observables \cite{bao20, bao21}. Following Sec.~\ref{sec:model}, we consider the strongly anharmonic regime $|U| \gg \Gamma, NJ$ without imposing any hierarchy between the monitoring rate $\Gamma$ and the Bose-enhanced hopping amplitude $NJ$.

To isolate the intra-subspace dynamics in the presence of continuous measurements, we eliminate the inter-subspace hopping superoperator $\mathcal{L}_{V_U}^{(2)}$ at leading order. Exploiting the fact that the unperturbed interaction superoperator $\mathcal{L}_{H_0}^{(2)}$ and the measurement dissipator $\mathcal{L}_{M}^{(2)}$ are simultaneously diagonal in the replicated Fock basis, we define the SW generator $\mathcal{S}^{(2)}$ through
\begin{align}
    [\mathcal{S}^{(2)},\mathcal{L}_{M}^{(2)}+i\mathcal{L}_{H_0}^{(2)}]=-i\mathcal{L}_{V_U}^{(2)},
    \label{eq:L_SW_S_commutator}
\end{align}
Evaluating Eq.~\eqref{eq:L_SW_S_commutator} in the replicated occupation basis yields the off-diagonal matrix elements
\begin{align}
    \brakett{A^{(2)}}{\mathcal{S}^{(2)}}{B^{(2)}}=i\frac{\brakett{A^{(2)}}{\mathcal{L}_{V_U}^{(2)}}{B^{(2)}}}{i(E_A-E_B)+(d_A-d_B)\Gamma}.
    \label{eq:S_L_SW_large_anharmonicity}
\end{align}
where $\kett{A^{(2)}}$ and $\kett{B^{(2)}}$ are replicated Fock states belonging to distinct anharmonicity subspaces (we omit the tilde from now on). Here, $E_X$ denotes the unperturbed replicated energy eigenvalue of $\mathcal{L}_{H_0}^{(2)}$, while $d_X$ counts the number of lattice sites at which the four replica indices of $\kett{X^{(2)}}$ fail to share the same occupation. Equation~\eqref{eq:S_L_SW_large_anharmonicity} shows that inter-subspace virtual transitions are suppressed by two cooperative mechanisms: an energetic blockade from the anharmonicity gap $E_A - E_B$ and dissipative damping induced by continuous monitoring.

Substituting Eq.~\eqref{eq:L_SW_S_commutator} into Eq.~\eqref{eq:L_SW}, the transformed Liouvillian expands as
\begin{align}  
    \mathcal{L}_{\textnormal{SW}}^{(2)}=&\mathcal{L}_{M}^{(2)}+i\mathcal{L}_{H_0}^{(2)}+i\mathcal{L}_{V_0} ^{(2)}\nonumber \\
    &+[\mathcal{S}^{(2)},i\mathcal{L}_{V_0}^{(2)}]+\frac{1}{2}[\mathcal{S}^{(2)},i\mathcal{L}_{V_U}^{(2)}]+ \cdots
    \label{eq:L_intra_subspace}
\end{align}
Using the Hilbert-space decomposition $\mathcal{H} = \mathcal{P} \oplus \mathcal{Q}$ of Eq.~\eqref{eq:H_PQ_decomposition}, where $\{\ket{a},\ket{a'}\} \in \mathcal{P}$ and $\{\ket{b}\} \in \mathcal{Q}$ are separated by a large energy gap $\Delta E_{ba}=E_b-E_a$, let $\mathcal{P}^{(2)} = \mathcal{P}^{\otimes 4}$ denote the projector onto the four-replica targer subspace, in which every replica $r \in \{1,2,3,4\}$ has local site occupations restricted to $\{N, N+1\}$, so that both diagonal states $\kett{a,a,a,a^{(2)}}$ and off-diagonal states $\kett{a',a,a,a^{(2)}}$ lie within $\mathcal{P}^{(2)}$, and let $\mathcal{Q}^{(2)} = \hat{I}^{\otimes 4} - \mathcal{P}^{(2)}$ be its orthogonal complement. Projecting Eq.~\eqref{eq:L_intra_subspace} onto $\mathcal{P}^{(2)}$ eliminates the first-order commutator $[\mathcal{S}^{(2)}, i\mathcal{L}_{V_0}^{(2)}]$, because $\mathcal{P}^{(2)}\mathcal{S}^{(2)}\mathcal{P}^{(2)} = 0$ (no intra-subspace hops enter $\mathcal{S}^{(2)}$) whereas $\mathcal{L}_{V_0}^{(2)}$ is block-diagonal within $\mathcal{P}^{(2)} \oplus \mathcal{Q}^{(2)}$. Up to $\mathcal{O}(J^2/U)$, the effective intra-subspace Liouvillian is therefore
\begin{equation}
    \mathcal{L}_{\mathrm{eff}}^{(2)} = \mathcal{P}^{(2)}\mathcal{L}_{\textnormal{SW}}^{(2)}\mathcal{P}^{(2)} 
    = \mathcal{L}_{\textnormal{HC}}^{(2)} + \delta\mathcal{L}^{(2)},
    \label{eq:L_eff_2_total}
\end{equation}
where $\mathcal{L}_{\textnormal{HC}}^{(2)} = \mathcal{P}^{(2)}\big(i\mathcal{L}_{H_0}^{(2)} + i\mathcal{L}_{V_0}^{(2)} + \mathcal{L}_{M}^{(2)}\big)\mathcal{P}^{(2)}$ is the monitored hard-core boson Liouvillian, and the leading finite-$U$ correction is
\begin{equation}
    \delta\mathcal{L}^{(2)} = \frac{1}{2}\mathcal{P}^{(2)}[\mathcal{S}^{(2)}, i\mathcal{L}_{V_U}^{(2)}]\mathcal{P}^{(2)}.
    \label{eq:deltaL2_def}
\end{equation}

Let $\kett{A^{(2)}} = \kett{a_1, a_2, a_3, a_4^{(2)}} \in \mathcal{P}^{(2)}$ and $\kett{A'^{(2)}} = \kett{a'_1, a'_2, a'_3, {a'}_4^{(2)}} \in \mathcal{P}^{(2)}$ denote four-replica basis states in the targer subspace. Substituting the generator matrix elements from Eq.~\eqref{eq:S_L_SW_large_anharmonicity} into Eq.~\eqref{eq:deltaL2_def} gives
\begin{widetext}
\begin{align}
    \brakett{A^{(2)}}{ \delta\mathcal{L}^{(2)}}{ A'^{(2)}} 
    = -\frac{1}{2} \sum_{\kett{B^{(2)}} \in \mathcal{Q}^{(2)}} 
    &\brakett{A^{(2)} }{ \mathcal{L}_{V_U}^{(2)} }{ B^{(2)}} \brakett{B^{(2)} }{ \mathcal{L}_{V_U}^{(2)} }{ A'^{(2)}} \nonumber \\
    &\times \left[ \frac{1}{i(E_A - E_B) + (d_A - d_B)\Gamma}+ \frac{1}{i(E_{A'} - E_B) + (d_{A'} - d_B)\Gamma} \right].
    \label{eq:deltaL2_matrix_elements}
\end{align}
\end{widetext}
Writing $\mathcal{L}_{V_U}^{(2)} = \sum_{r=1}^4 (-1)^{r+1} \hat{V}_U^{(r)}$ with $\hat{V}_U^{(r)} = \hat{I}^{\otimes (r-1)} \otimes \hat{V}_U \otimes \hat{I}^{\otimes (4-r)}$, each action of $\hat{V}_U^{(r)}$ excites only a single replica $r$ from $\mathcal{P}$ into the high-energy subspace $\mathcal{Q}$. Consequently, any intermediate state $\kett{B^{(2)}} \in \mathcal{Q}^{(2)}$ with nonvanishing matrix elements in Eq.~\eqref{eq:deltaL2_matrix_elements} must have the form
\begin{equation}
    \kett{B^{(2)}} = \kett{a_1, \dots, b_r, \dots, a_4^{(2)}}, \qquad \ket{b_r} \in \mathcal{Q},
\end{equation}
and the return transition $\kett{B^{(2)}} \to \kett{A'^{(2)}}$ must act on the same replica $r$ to bring it back into $\mathcal{P}$ (requiring $a'_s = a_s$ for all $s \neq r$). All cross-replica terms $r \neq r'$ vanish identically under $\mathcal{P}^{(2)}(\cdots)\mathcal{P}^{(2)}$.

For a single-boson virtual process $a_r \to b_r \in \mathcal{Q}$, the anharmonicity gap takes two possible values depending on the active bond configuration: $E_{b_r} - E_{a_r} = U$ for $\ket{N,N} \to \ket{N\pm 1, N\mp 1}$ and $\ket{N+1,N+1} \to \ket{N+2, N}$ (or $\ket{N,N+2}$), and $E_{b_r} - E_{a_r} = 2U$ for $\ket{N,N+1} \to \ket{N-1, N+2}$ and $\ket{N+1,N} \to \ket{N+2, N-1}$. Partitioning the single-replica virtual subspace accordingly as $\mathcal{Q}_r^{(2)} = \mathcal{Q}_{r,1}^{(2)} \oplus \mathcal{Q}_{r,2}^{(2)}$, where $\mathcal{Q}_{r,m}^{(2)}$ ($m \in \{1,2\}$) denotes intermediate states separated by $\Delta E_m = mU$, the spectator replicas cancel out of the unitary energy differences:
\begin{align}
    E_A - E_B = E_{A'} - E_B &= (-1)^{r+1}(E_{a_r} - E_{b_r}) \nonumber \\
    &= -(-1)^{r+1} mU.
\end{align}
By contrast, $d_A - d_B$ and $d_{A'} - d_B$ depend on the occupations of all four replicas simultaneously, because $d_X = L - \sum_{j=1}^L \brakett{X^{(2)} }{ \Pi^{(2)}_j }{ X^{(2)}}$ counts the total number of sites at which the four replicas fail to share the same occupation, where $\Pi^{(2)}_j = \sum_{n=0}^{N_T} (\hat{P}_{j,n})^{\otimes 4}$ is the local agreement projector at site $j$. The measurement dissipator therefore couples the four replicas through the virtual denominators:
\begin{widetext}
\begin{align}
    \brakett{A^{(2)} }{ \delta\mathcal{L}^{(2)} }{  A'^{(2)}} 
    = -\frac{1}{2} \sum_{r=1}^4 \sum_{m=1}^{2} \sum_{\kett{B^{(2)}} \in \mathcal{Q}_{r,m}^{(2)}} 
    &\brakett{A^{(2)} }{  \hat{V}_U^{(r)} }{  B^{(2)}} \brakett{B^{(2)} }{  \hat{V}_U^{(r)} }{  A'^{(2)}} \nonumber \\
    &\times \left[ \frac{1}{-i(-1)^{r+1}mU + (d_A - d_B)\Gamma} + \frac{1}{-i(-1)^{r+1}mU + (d_{A'} - d_B)\Gamma} \right].
    \label{eq:deltaL2_sum_replicas}
\end{align}
\end{widetext}

To express Eq.~\eqref{eq:deltaL2_sum_replicas} in basis-independent superoperator form, we define the diagonal global mismatch-counting superoperator
\begin{equation}
    \hat{d} \equiv \Gamma^{-1}\mathcal{L}_M^{(2)} = L\hat{I}^{\otimes 4} - \sum_{j=1}^L \Pi^{(2)}_j,
\end{equation}
whose integer eigenvalues $d \in \{0, 1, \dots, L\}$ count the total number of mismatched sites across the chain ($d = 0$ for fully aligned configurations and $d = L$ when every site exhibits a replica discrepancy; within a fixed total-excitation sector, $d = 1$ is forbidden by particle-number conservation). Distinguishing global mismatch sectors from the local site-$j$ agreement projectors $\Pi^{(2)}_j$, we introduce the orthogonal projectors $\hat{\Lambda}_d$ onto the eigenspaces of $\hat{d}$ with eigenvalue $d$:
\begin{equation}
    \hat{d}\,\hat{\Lambda}_d = d\,\hat{\Lambda}_d, \qquad \sum_{d=0}^{L} \hat{\Lambda}_d = \hat{I}^{\otimes 4}, \qquad \hat{\Lambda}_d \hat{\Lambda}_{d'} = \delta_{d,d'}\hat{\Lambda}_d.
    \label{eq:Lambda_d_properties}
\end{equation}

Because $\hat{d}$ does not commute with the hopping superoperator $\hat{V}_U^{(r)}$, we insert three complete resolutions of the identity, $\sum_{d=0}^L \hat{\Lambda}_d = \hat{I}^{\otimes 4}$, flanking the two virtual hopping operators, yielding the exact superoperator form
\begin{widetext}
\begin{align}
    \delta\mathcal{L}^{(2)} = -\frac{1}{2} \sum_{r=1}^4 \sum_{m=1}^{2} \sum_{d_1, d_B, d_2 = 0}^{L} 
    &\left[ \frac{1}{-i(-1)^{r+1}mU + (d_1 - d_B)\Gamma} + \frac{1}{-i(-1)^{r+1}mU + (d_2 - d_B)\Gamma} \right] \nonumber \\
    &\times \mathcal{P}^{(2)} \hat{\Lambda}_{d_1} \hat{V}_U^{(r)} \mathcal{Q}_{r,m}^{(2)} \hat{\Lambda}_{d_B} \hat{V}_U^{(r)} \hat{\Lambda}_{d_2} \mathcal{P}^{(2)}.
    \label{eq:deltaL2_operator_exact}
\end{align}
At zeroth order in $\Gamma/U$, the dissipative shifts $(d_1 - d_B)\Gamma$ and $(d_2 - d_B)\Gamma$ vanish from the denominators, and the three sector sums collapse via $\sum_{d=0}^L \hat{\Lambda}_d = \hat{I}^{\otimes 4}$. Introducing the standard single-copy second-order hard-core Hamiltonian correction $\delta\hat{H}_{\textnormal{HC}}^{(2)} = -\sum_{m=1}^2 \mathcal{P}\hat{V}_U\mathcal{Q}_m (mU)^{-1} \mathcal{Q}_m\hat{V}_U\mathcal{P}$, the four replicas decouple into the standard unitary Liouvillian projected onto $\mathcal{P}^{(2)}$:
\begin{equation}
    \delta\mathcal{L}^{(2)}\big|_{\Gamma \ll |U|} = i \sum_{r=1}^4 (-1)^{r+1} \mathcal{P}^{\otimes (r-1)} \otimes \delta\hat{H}_{\textnormal{HC}}^{(2)} \otimes \mathcal{P}^{\otimes (4-r)}.
    \label{eq:L_SW_0th_order}
\end{equation}
Expanding Eq.~\eqref{eq:deltaL2_sum_replicas} to first order in $\Gamma/U$ using $\big[-i(-1)^{r+1}mU + \Delta d\,\Gamma\big]^{-1} \approx i(-1)^{r+1}/(mU) + \Delta d\,\Gamma/(mU)^2$ gives
\begin{align}
    \brakett{A^{(2)} }{ \delta\mathcal{L}^{(2)} }{ A'^{(2)}} 
    \approx \;&i \sum_{r=1}^4 (-1)^{r+1} \brakett{A^{(2)} }{ \delta\hat{H}_{\textnormal{HC}}^{(2),(r)} }{ A'^{(2)}} \nonumber \\
    &- \sum_{r=1}^4 \sum_{m=1}^{2} \frac{\Gamma}{2(mU)^2} \sum_{\kett{B^{(2)}} \in \mathcal{Q}_{r,m}^{(2)}} 
    \brakett{A^{(2)} }{ \hat{V}_U^{(r)} }{ B^{(2)}} \brakett{B^{(2)} }{ \hat{V}_U^{(r)} }{ A'^{(2)}} \big(d_A + d_{A'} - 2d_B\big).
    \label{eq:deltaL2_first_Gamma}
\end{align}
\end{widetext}
For aligned diagonal states ($A' = A$, $d_A = 0$), every virtual excitation into $\mathcal{Q}$ breaks alignment on both active sites ($d_B = 2$, so $d_A + d_{A'} - 2d_B = -4$), contributing a positive real decay rate $\sum_{r=1}^{4}\sum_{m=1}^2 \frac{2\Gamma}{(mU)^2} \sum_{\kett{B^{(2)}}\in\mathcal{Q}_{r,m}^{(2)}} \left|\brakett{A^{(2)}}{\hat{V}_U^{(r)}}{B^{(2)}}\right|^2$. Crucially, this term represents non-trace-preserving probability leakage out of the targer subspace $\mathcal{P}$ rather than pure intra-subspace decoherence: applying the same expansion to the single-copy Liouvillian ($R=1$, with $r \in \{1,2\}$) yields $\sum_{b \in \mathcal{Q}} \frac{4\Gamma |V_{ba}|^2}{\Delta E_{ba}^2} = \gamma_{a \to \mathcal{Q}}$, matching the inter-subspace escape rate derived via adiabatic elimination in Sec.~\ref{sec:quasi_steady_state_density} (and $2\gamma_{a\to\mathcal{Q}}$ for $R=2$, as simultaneous jumps across both copies double the loss rate of the $p_{\mathbf{m}|\mathcal{T}}^2$ replica weight).

In the replicated Fock basis, when replica $r$ hops a boson from site $k$ to an adjacent site $j$, only the local agreement projectors on sites $j$ and $k$ can change, so $d_A - d_B = \brakett{B^{(2)}}{\Pi_j^{(2)} + \Pi_k^{(2)}}{B^{(2)}} - \brakett{A^{(2)}}{\Pi_j^{(2)} + \Pi_k^{(2)}}{A^{(2)}}$. Evaluating $\brakett{B^{(2)}}{\Pi_j^{(2)} + \Pi_k^{(2)}}{B^{(2)}}$ for the three inter-subspace hopping channels gives
\begin{align}
    d_A - d_B = &\;-\brakett{A^{(2)}}{\Pi_j^{(2)}}{A^{(2)}} - \brakett{A^{(2)}}{\Pi_k^{(2)}}{A^{(2)}} \nonumber \\
    &+ \begin{cases}
        \prod_{s\neq r} \delta_{n_k^{(s)}, N}, & \ket{N+1_j, N+1_k}_r  \\
        & \quad \to \ket{N+2_j, N_k}_r, \\
        \prod_{s\neq r} \delta_{n_j^{(s)}, N+1}, & \ket{N_j, N_k}_r  \\
        & \quad \to \ket{N+1_j, N-1_k}_r,\\
        0, & \ket{N+1_j, N_k}_r  \\
        & \quad \to \ket{N+2_j, N-1_k}_r,
    \end{cases}
    \label{eq:dA_minus_dB_rule}
\end{align}
and analogously for $d_{A'} - d_B$. Thus, $d_A - d_B \in \{-2, -1, 0, +1\}$ for the $\Delta E = U$ channels (where one site remains in $\{N, N+1\}$ and can align with the spectator replicas), whereas $d_A - d_B \in \{-2, -1, 0\}$ for the $\Delta E = 2U$ channel (where both sites leave $\{N, N+1\}$, so $\Pi_j^{(2)} = \Pi_k^{(2)} = 0$ in $\kett{B^{(2)}}$).

In summary, analogous to the second-order unitary corrections in Eqs.~\eqref{eq:BH_HCB_Eint}-\eqref{eq:BH_HCB_Jlr}, virtual excursions outside the initial subspace dress the monitored intra-subspace generator with $\mathcal{O}(N^2 J^2 / |U|)$ interaction, tunneling, and measurement-induced decoherence terms, all of which vanish in the hard-core limit $|U|\to \infty$. Taken together, the replicated Schrieffer-Wolff analysis above clarifies both the physical structure of the effective prethermal generator and the role of the $R=2$ representation. First, Eqs.~\eqref{eq:S_L_SW_large_anharmonicity} and~\eqref{eq:deltaL2_operator_exact} show that virtual excursions out of $\mathcal{P}^{(2)}$ acquire complex energy-dissipation denominators of the form $\pm iU + \Delta d\,\Gamma$: whenever $\Gamma/|U|$ is non-negligible, the dependence of the site-mismatch change $\Delta d$ on the spectator copies dynamically couples distinct replicas (which decouple only in the weak-monitoring limit $\Gamma \ll |U|$), while the real part of the denominator introduces a non-Hermitian decay channel of order $\mathcal{O}(\Gamma N^2 J^2/U^2)$ [Eq.~\eqref{eq:deltaL2_first_Gamma}] representing measurement-assisted leakage into $\mathcal{Q}^{(2)}$. Second, these finite-$U$ corrections preserve the exact strong $U(1)$ particle-number conservation and replica-permutation symmetries of the prethermal subspace, renormalizing its effective kinetic and dissipative rates, while breaking its emergent free-fermion integrability via second-order interactions and next-nearest-neighbor hopping. Finally, although quantitative observables in the unnormalized $R=2$ ensemble are weighted by $p_{\mathbf{m}|\mathcal{T}}^2$ rather than the conditional Born probability $p_{\mathbf{m}|\mathcal{T}}$ (requiring the $R \to 1$ limit to eliminate this $p_{\mathbf{m}|\mathcal{T}}^2$ trajectory bias, as detailed in Sec.~\ref{sec:quasi_steady_state} and Appendix~\ref{app:replica_formalism}), the $R=2$ generator captures the underlying symmetry structure and competition between coherent scrambling and measurement-induced localization expected to persist in the $R \to 1$ limit \cite{bao20, bao21}, including in the parameter regime where second-order interactions break free-fermion integrability.

\section{The emergence of a Quasi-Steady State under continuous monitoring}\label{sec:quasi_steady_state}
Analyzing the properties of higher excited states is complex because the true infinite-time steady state in the replicated space spans the entire Hilbert space. However, initializing the system within a strongly anharmonic subspace gives rise to a long-lived prethermal regime governed by an intermediate quasi-steady state. To establish the temporal domain of validity of the effective intra-subspace models derived in Secs.~\ref{sec:model} and~\ref{sec:averaged_monitoring}, we determine the characteristic timescales governing internal relaxation $\tau_{\textnormal{rel}}$ and inter-subspace escape $\tau_{\textnormal{sub}}$, specifically quantifying the lifetime over which the system remains confined to its initial anharmonicity subspace before leaking into other sectors due to continuous monitoring.

\subsection{Typical timescales in the averaged density matrix}\label{sec:quasi_steady_state_density}
We begin by analyzing the unconditional master equation~\eqref{eq:averaged_density_matrix_equation_1}, recast in standard Lindblad form as $\frac{d\overline{\rho}(t)}{dt}=-i[\hat{H}, \overline{\rho} (t)] + \mathcal{D}[\overline{\rho}(t)]$, where $\mathcal{D}$ is the dissipator describing projective local occupation measurements at rate $\Gamma$:
\begin{align}
    \mathcal{D}[\overline{\rho}(t)]&=\Gamma  \sum_{j=1}^L \sum_{n=0}^{d-1} \left( \hat{P}^{}_{j,n} \overline{\rho}(t) \hat{P}_{j,n}^\dagger-\frac{1}{2}\{\hat{P}_{j,n}^\dagger \hat{P}^{}_{j,n}, \overline{\rho}(t) \}\right) \nonumber \\
    &=- \Gamma\left( L\overline{\rho}(t) 
-   \sum_{j=1}^L \sum_{n=0}^{d-1} \hat{P}^{}_{j,n} \overline{\rho}(t) \hat{P}_{j,n}^\dagger\right).
    \label{eq:Dissipator_Lindblad}
\end{align}
Evaluated in the Fock occupation basis $\ket{a}=\ket{n_1^{(a)},n_2^{(a)},\dots,n_L^{(a)}}$, the dissipator acts diagonally on the density matrix elements as $\mathcal{D}[\overline{\rho}]_{ab}=-\Gamma d(a,b) \rho_{ab}$, where $d(a,b)$ counts the number of lattice sites $j$ at which $n_{j}^{(a)} \neq n_{j}^{(b)}$. Because the single-particle hopping operator $\hat{V} = \hat{V}_0 + \hat{V}_U$ moves only one excitation between nearest-neighbor sites at a time, any pair of states $\ket{a}$ and $\ket{b}$ directly coupled by tunneling ($\braket{a|\hat{V}|b} \neq 0$) differs in occupation at exactly two sites, yielding $d(a,b)=2$. The dissipator thus leaves diagonal populations invariant while exponentially damping the off-diagonal coherences responsible for nearest-neighbor hopping at the characteristic dephasing rate $\gamma_{\textnormal{deph}}=2\Gamma$.

To analyze both intra- and inter-subspace dynamics on an equal footing, we partition the Hamiltonian in Eq.~\eqref{H_BH} as $\hat{H}=\hat{H}_0+\hat{V}$, where $\hat{H}_0$ contains the unperturbed on-site energy and interaction terms and $\hat{V}$ denotes the nearest-neighbor tunneling perturbation. Using the Hilbert-space decomposition $\mathcal{H} = \mathcal{P} \oplus \mathcal{Q}$ of Eq.~\eqref{eq:H_PQ_decomposition}, let $\mathcal{P}$ denote the target initial anharmonicity subspace with internal couplings $V_{a'a} = \braket{a'|\hat{V}|a}$ (characterized by scale $V_{\textnormal{int}}$) and inter-subspace couplings $V_{ba} = \braket{b|\hat{V}|a}$ (characterized by scale $V_{\textnormal{out}}$) to states $\ket{b} \in \mathcal{Q}$ separated by energy gaps $\Delta E_{ba} \equiv E_b - E_a$. We consider the strongly anharmonic regime satisfying $|V_{\textnormal{out}}| \ll |\Delta E_{ba}|$.

From $\frac{d \rho_{ij}}{dt}=\braket{i|-i[\hat{H}_0+\hat{V}, \hat{\rho}]+\mathcal{D}[\hat{\rho}]|j}$, the exact equation of motion for the diagonal populations within $\mathcal{P}$ reads
\begin{align}
    \frac{d \rho_{aa}}{dt}=&-i\sum_{c}(V_{ac}\rho_{ca}-\rho_{ac}V_{ca}) \nonumber \\
    =&-i\sum_{a'\in \mathcal{P},a' \neq a}(V_{aa'}\rho_{a'a}-\rho_{aa'}V_{a'a}) \nonumber\\
    &-i\sum_{b\in \mathcal{Q}}(V_{ab}\rho_{ba}-\rho_{ab}V_{ba}) \nonumber\\
    =&2\sum_{a'\in \mathcal{P},a' \neq a}\textnormal{Im}(V_{aa'}\rho_{a'a})+2\sum_{b\in \mathcal{Q}}\textnormal{Im}(V_{ab}\rho_{ba}).
    \label{eq:averaged_population_exact}
\end{align}
To identify a prethermal quasi-steady state confined to $\mathcal{P}$, we must determine two characteristic timescales: the internal relaxation time $\tau_{\textnormal{rel}}$ required for the system to equilibrate across $\mathcal{P}$, and the subspace lifetime $\tau_{\textnormal{sub}}$ below which leakage into $\mathcal{Q}$ remains negligible. A well-defined quasi-steady regime emerges whenever $\tau_{\textnormal{rel}} \ll t \ll \tau_{\textnormal{sub}}$, ensuring sufficient time for the dynamics to explore $\mathcal{P}$ thoroughly before significant probability escapes into other anharmonicity subspaces.

\subsubsection{Internal dynamics within subspace $\mathcal{P}$}
To leading order in $J/U$, the effective intra-subspace dynamics map onto a one-dimensional tight-binding chain of hard-core bosons (or, via a Jordan-Wigner transformation, spinless free fermions) with nearest-neighbor hopping amplitude $J_{\textnormal{eff}} = |V_{\textnormal{int}}|$ subjected to local density dephasing at rate $\Gamma$. For a system initialized in $\mathcal{P}$, the timescale $\tau_{\textnormal{rel}}$ for the unconditional density matrix $\overline{\rho}(t)$ to relax to the maximally mixed quasi-steady state $\hat{\rho}_{\textnormal{qss}} = \hat{I}_{\mathcal{P}}/D_{\mathcal{P}}$ is governed by the competition between the chain length $L$ and the dephasing-limited mean free path $\ell_{\textnormal{mfp}} = v_g \tau_{\textnormal{scatt}} \sim J_{\textnormal{eff}}/\Gamma$, set by the characteristic group velocity $v_g \sim J_{\textnormal{eff}}$ and measurement scattering time $\tau_{\textnormal{scatt}} \sim 1/\Gamma$ \cite{eisler2011}:

\paragraph{Diffusive Regime ($L \gg J_{\textnormal{eff}}/\Gamma$)}
When the chain length exceeds the mean free path, covering both the strict Zeno limit ($\Gamma \gg J_{\textnormal{eff}}$, where $\ell_{\textnormal{mfp}} \ll 1$ and nearest-neighbor hops reduce to an incoherent random walk at rate $2J_{\textnormal{eff}}^2/\gamma_{\textnormal{deph}} = J_{\textnormal{eff}}^2/\Gamma$) and weakly monitored long chains ($\Gamma \ll J_{\textnormal{eff}} \ll L\Gamma$, where excitations scatter every $\sim \ell_{\textnormal{mfp}}$ sites), coarse-grained density transport is governed by classical diffusion with diffusion constant $D \sim \ell_{\textnormal{mfp}}^2/\tau_{\textnormal{scatt}} \sim J_{\textnormal{eff}}^2 / \Gamma$ \cite{znidaric2010, eisler2011, cai2013, znidaric2015}. The slowest hydrodynamic density mode, with wavevector $k_1 = \pi/L$, decays at rate $\Delta_{\mathcal{L}} \sim D k_1^2 \sim J_{\textnormal{eff}}^2 / (L^2 \Gamma)$ \cite{cai2013, znidaric2015}, yielding a global relaxation time that scales quadratically with system size:
\begin{equation}
    \tau_{\textnormal{rel}} \sim \frac{1}{\Delta_{\mathcal{L}}} \sim \frac{L^2 \Gamma}{J_{\textnormal{eff}}^2}.
\end{equation}
In this regime, increasing the background occupation $N$ (and hence $J_{\textnormal{eff}}$) enlarges the Liouvillian gap and accelerates unconditional relaxation.

\paragraph{Ballistic Regime ($L \ll J_{\textnormal{eff}}/\Gamma$)}
When the mean free path exceeds the chain length, excitations propagate ballistically across the lattice on the transit time $t_{\textnormal{bal}} \sim L / J_{\textnormal{eff}} \ll 1/\Gamma$ without scattering. However, because unitary hopping alone preserves state purity, global relaxation of $\overline{\rho}(t)$ to the maximally mixed state $\hat{\rho}_{\textnormal{qss}}$ remains bottlenecked by measurement-induced decoherence rather than ballistic transit \cite{znidaric2015}:
\begin{equation}
    \tau_{\textnormal{rel}} \sim \frac{1}{\Gamma}.
\end{equation}
For example, in an open $L=2$ half-filled chain spanned by $\{\ket{N+1,N}, \ket{N,N+1}\}$, the single-copy Liouvillian has eigenvalues $\lambda_0 = 0$, $\lambda_1 = \gamma_{\textnormal{deph}} = 2\Gamma$, and $\lambda_\pm = \Gamma \pm \sqrt{\Gamma^2 - 4J_{\textnormal{eff}}^2}$, so in the underdamped ballistic regime ($2J_{\textnormal{eff}} > \Gamma$) the Liouvillian gap saturates at $\Delta_{\mathcal{L}} = \gamma_{\textnormal{deph}}/2 = \Gamma$. Combining both regimes, the unconditional intra-subspace relaxation time scales as
\begin{equation}
    \tau_{\textnormal{rel}} \sim \max\!\left(\frac{1}{\Gamma},\, \frac{L^2 \Gamma}{J_{\textnormal{eff}}^2}\right).
    \label{eq:tau_rel_combined}
\end{equation}

\subsubsection{Inter-subspace leakage ($\mathcal{P} \to \mathcal{Q}$)}
To determine the rate at which population leaks from $\mathcal{P}$ into $\mathcal{Q}$, we adiabatically eliminate the fast inter-subspace coherences $\rho_{ba}(t)$ between $\ket{a} \in \mathcal{P}$ and $\ket{b} \in \mathcal{Q}$. Using $V_{aa} = V_{bb} = 0$, the exact equation of motion for $\rho_{ba}=\braket{b|\hat{\rho}|a}$ is
\begin{align}
    \frac{d \rho_{ba}}{dt}=&-(i\Delta E_{ba}+\gamma_{\textnormal{deph}})\rho_{ba}-iV_{ba}(\rho_{aa}-\rho_{bb}) \nonumber \\
    &-i\sum_{c \neq a} V_{bc} \rho_{ca}+i\sum_{c' \neq b} V_{c'a} \rho_{bc'},
\end{align}
where the sums run over the full Fock basis. In the strongly anharmonic regime $|U| \gg J_{\textnormal{eff}}, \Gamma$, the inter-subspace coherences $\rho_{ba}$ oscillate rapidly at frequency $|\Delta E_{ba}| \sim |U|$ and decay at rate $\gamma_{\textnormal{deph}} = 2\Gamma$, relaxing on the fast timescale $\tau_{\textnormal{fast}} \sim (\Delta E_{ba}^2 + \gamma_{\textnormal{deph}}^2)^{-1/2} \approx |U|^{-1}$. Because $\hat{\rho}_{\mathcal{P}}(t)$ evolves on much slower intra-subspace timescales ($\sim J_{\textnormal{eff}}^{-1}, \Gamma^{-1}$), while populations in $\mathcal{Q}$ remain perturbatively small ($\rho_{bb} \sim \mathcal{O}(J_{\textnormal{eff}}^2/U^2)$) for $t \ll \tau_{\textnormal{sub}}$, we adiabatically eliminate $\rho_{ba}$ by setting $\dot{\rho}_{ba} \approx 0$ and retaining all leading-order intra-subspace source terms ($c \in \mathcal{P}$):
\begin{align}
    \rho_{ba}(t) \approx \frac{-i}{i\Delta E_{ba} + \gamma_{\textnormal{deph}}} \sum_{a' \in \mathcal{P}} V_{ba'} \rho_{a'a}(t).
    \label{eq:rho_ba_adiabatic}
\end{align}
The off-diagonal intra-subspace terms ($a' \neq a$) in Eq.~\eqref{eq:rho_ba_adiabatic} split upon substitution into Eq.~\eqref{eq:averaged_population_exact} into a Hermitian second-order renormalization of intra-subspace dynamics (which conserves total probability within $\mathcal{P}$) and $\mathcal{O}(\gamma_{\textnormal{deph}}/\Delta E_{ba}^2)$ off-diagonal dissipative corrections bounded by $|\rho_{a'a}| \le \sqrt{\rho_{aa}\rho_{a'a'}}$. Moreover, these off-diagonal contributions are suppressed throughout the Zeno regime ($\rho_{a'a} \sim \mathcal{O}(J_{\textnormal{eff}}/\Gamma)$) and vanish as the state approaches $\hat{\rho}_{\textnormal{qss}} = \hat{I}_{\mathcal{P}}/D_{\mathcal{P}}$ for $t \gtrsim \tau_{\textnormal{rel}}$. Retaining the leading diagonal channel ($a' = a$) therefore isolates the state-resolved incoherent escape rate from $\ket{a}\in\mathcal{P}$ to $\ket{b}\in\mathcal{Q}$,
\begin{align}
    \gamma_{a\to b} = \frac{2\gamma_{\textnormal{deph}}|V_{ba}|^2}{\Delta E_{ba}^2 + \gamma_{\textnormal{deph}}^2} = \frac{4\Gamma |V_{ba}|^2}{\Delta E_{ba}^2 + 4\Gamma^2},
    \label{eq:rate_a_b}
\end{align}
with total escape rate $\gamma_{a\to\mathcal{Q}} = \sum_{b\in\mathcal{Q}} \gamma_{a\to b}$ (which vanishes identically for $\Gamma = 0$, confirming that irreversible inter-subspace leakage is solely measurement-induced) [Fig. \ref{fig:schematic}A, top].

For a generic configuration $\ket{a} \in \mathcal{P}$ in an open chain of length $L$ ($L-1$ nearest-neighbor bonds, $N \ge 1$), each uniform bond $(N,N)$ or $(N+1,N+1)$ provides two escape channels into $\mathcal{Q}$ with energy gap $|U|$, whereas each domain-wall bond $(N,N+1)$ or $(N+1,N)$ supports one intra-subspace hop and only one escape channel into $\mathcal{Q}$ with gap $2|U|$. Consequently, the total number of escape channels scales extensively between $L-1$ (for a N\'eel-like state, all with gap $2|U|$) and $2L-3$ (for a single-domain-wall state: $2L-4$ channels with gap $|U|$ plus one with gap $2|U|$). Because a gap of $|U|$ enhances each individual transition rate $\gamma_{a\to b} \propto (\Delta E_{ba}^2 + 4\Gamma^2)^{-1}$ by up to a factor of $4$ relative to a gap of $2|U|$ for $|U| \gg \Gamma$, the total state-dependent leakage rate $\gamma_{a\to\mathcal{Q}} = \sum_{b\in\mathcal{Q}} \gamma_{a\to b}$ varies across $\mathcal{P}$ by at most an $\mathcal{O}(1)$ factor of up to $\sim 8$ ($\approx 2 \times 4$), while maintaining a uniform extensive scaling $\gamma_{a\to\mathcal{Q}} \sim L \gamma_{a\to b}$.

\subsubsection{Subspace lifetime and effective dynamics}
The dynamics remain confined to the initial subspace $\mathcal{P}$ as long as the total probability lost to $\mathcal{Q}$ is negligible, $1 - \sum_{a \in \mathcal{P}} \rho_{aa}(t) \ll 1$. Although the exact loss rate is the population-weighted average $\sum_{a \in \mathcal{P}} \gamma_{a\to \mathcal{Q}} \rho_{aa}(t)$, the bounded $\mathcal{O}(1)$ variation of $\gamma_{a\to\mathcal{Q}}$ across $\mathcal{P}$ established above justifies characterizing the macroscopic escape by a typical, state-independent leakage rate $\overline{\gamma_{\mathcal{P} \to \mathcal{Q}}} \sim L \gamma_{a \to b}$. This defines the operational subspace lifetime $\tau_{\textnormal{sub}} = 1/\overline{\gamma_{\mathcal{P} \to \mathcal{Q}}}$. Crucially, a well-separated prethermal hard-core window ($\tau_{\textnormal{rel}} \ll \tau_{\textnormal{sub}}$) exists only when $\Gamma \ll |U|$. In this regime, Eq.~\eqref{eq:rate_a_b} simplifies to
\begin{align}
    \overline{\gamma_{\mathcal{P}\to\mathcal{Q}}} \sim L\frac{4\Gamma J_{\textnormal{eff}}^2}{U^2}, \qquad \tau_{\textnormal{sub}} = \frac{1}{\overline{\gamma_{\mathcal{P}\to\mathcal{Q}}}} \sim \frac{U^2}{4L\Gamma J_{\textnormal{eff}}^2},
    \label{eq:tau_sub_weak}
\end{align}
so leakage is quadratically suppressed by the anharmonicity gap $|U|$ [Fig. \ref{fig:schematic}A, bottom]. By contrast, in the strong-monitoring limit $\Gamma \gtrsim |U|$, measurement-induced level broadening bridges the anharmonicity gap: the inter-subspace leakage rate per bond ($\sim J_{\textnormal{eff}}^2/\Gamma$) becomes comparable to the intra-subspace Zeno hopping rate, yielding $\tau_{\textnormal{rel}} \sim L^2\Gamma/J_{\textnormal{eff}}^2$ and $\tau_{\textnormal{sub}} \sim \Gamma/(L J_{\textnormal{eff}}^2)$. Hence $\tau_{\textnormal{rel}}/\tau_{\textnormal{sub}} \sim L^3 \gg 1$, ruling out any prethermal hard-core window for $L \ge 2$; we therefore restrict our analysis hereafter to $\Gamma \ll |U|$.

Because $\tau_{\textnormal{sub}}(L) \propto L^{-1}$ in Eq.~\eqref{eq:tau_sub_weak} decreases with system size, maintaining $\tau_{\textnormal{rel}} \ll \tau_{\textnormal{sub}}$ further imposes an algebraic ceiling $L \ll L_{\max}$ on the chain length. Equating $\tau_{\textnormal{sub}}(L)$ with the diffusive relaxation time $\tau_{\textnormal{rel}} \sim L^2\Gamma/J_{\textnormal{eff}}^2$ for $L \gg J_{\textnormal{eff}}/\Gamma$, and with the ballistic decoherence time $\tau_{\textnormal{rel}} \sim 1/\Gamma$ for $L \ll J_{\textnormal{eff}}/\Gamma$ (which automatically ensures $t_{\textnormal{bal}} \sim L/J_{\textnormal{eff}} \ll \tau_{\textnormal{rel}} \ll \tau_{\textnormal{sub}}$ throughout the ballistic branch), gives
\begin{equation}
    L_{\max} \sim \begin{cases}
        \left(\dfrac{|U|}{2\Gamma}\right)^{2/3} & \text{for } L \gg J_{\textnormal{eff}}/\Gamma, \\
        \dfrac{U^2}{4 J_{\textnormal{eff}}^2} & \text{for } L \ll J_{\textnormal{eff}}/\Gamma.
    \end{cases}
    \label{eq:L_max_bound}
\end{equation}

Within the resulting prethermal regime $t \ll \tau_{\textnormal{sub}}$ (for $L \ll L_{\max}$), the effective intra-subspace description derived in Sec.~\ref{sec:perturbative_monitoring} remains valid, and the populations inside $\mathcal{P}$ obey the hybrid quantum-classical rate equation
\begin{align}
    \frac{d \rho_{aa}}{dt}=&-i\sum_{a'\in \mathcal{P},a' \neq a}(V_{aa'}\rho_{a'a}-\rho_{aa'}V_{a'a}) \nonumber \\
    &-\sum_{b\in \mathcal{Q}}\gamma_{a\to b}\rho_{aa},
\label{eq:rho_aa_hybrid}
\end{align}
where the first term describes coherent internal evolution within $\mathcal{P}$ and the second acts as a slow probability sink into $\mathcal{Q}$ (neglecting backflow from $\mathcal{Q}$ at times $t \ll \tau_{\textnormal{sub}}$).

\subsection{Typical timescales in replicated space}\label{sec:replicated_timescales}
We now extend the timescale analysis of Sec.~\ref{sec:quasi_steady_state_density} from the unconditional density matrix to conditional trajectory statistics and their replicated representation \cite{bao20, bao21, martinvazquez23}. For the physical Born-rule trajectory ensemble, corresponding to the $R \to 1$ replica limit, the trajectory-averaged probability weight outside $\mathcal{P}$ is identically equal to the unconditional leakage probability:
\begin{equation}
    \overline{\Tr(\hat{\Pi}_{\mathcal{Q}} \hat{\rho}_{\text{traj}}(t))} = \Tr(\hat{\Pi}_{\mathcal{Q}} \overline{\rho}(t)) = 1 - \sum_{a \in \mathcal{P}} \rho_{aa}(t),
    \label{eq:leakage_Born_rule_limit}
\end{equation}
where $\hat{\Pi}_{\mathcal{Q}} = \hat{I} - \hat{\mathcal{P}}$ projects onto $\mathcal{Q}$. Consequently, the single-copy subspace lifetime $\tau_{\textnormal{sub}} \propto U^2$ in Eq.~\eqref{eq:tau_sub_weak} directly bounds the escape of typical physical quantum trajectories from $\mathcal{P}$. Under the same conditions established in Sec.~\ref{sec:quasi_steady_state_density} ($\Gamma \ll |U|$ and $L \ll L_{\max}$), inter-subspace jumps across the Born-rule ensemble are negligible throughout the parametrically broad prethermal window $\tau_{\textnormal{rel}} \ll t \ll \tau_{\textnormal{sub}}$, so both the unconditional state and individual trajectories evolve within the effective intra-subspace theory supported on $\mathcal{P}$. Practically, Eq.~\eqref{eq:leakage_Born_rule_limit} guarantees that numerical trajectory simulations and experiments operating inside this window directly probe prethermal trajectory-averaged observables such as entanglement entropy and purity.

\begin{figure*}[t]
    \centering
    \includegraphics[width=1.0\linewidth]{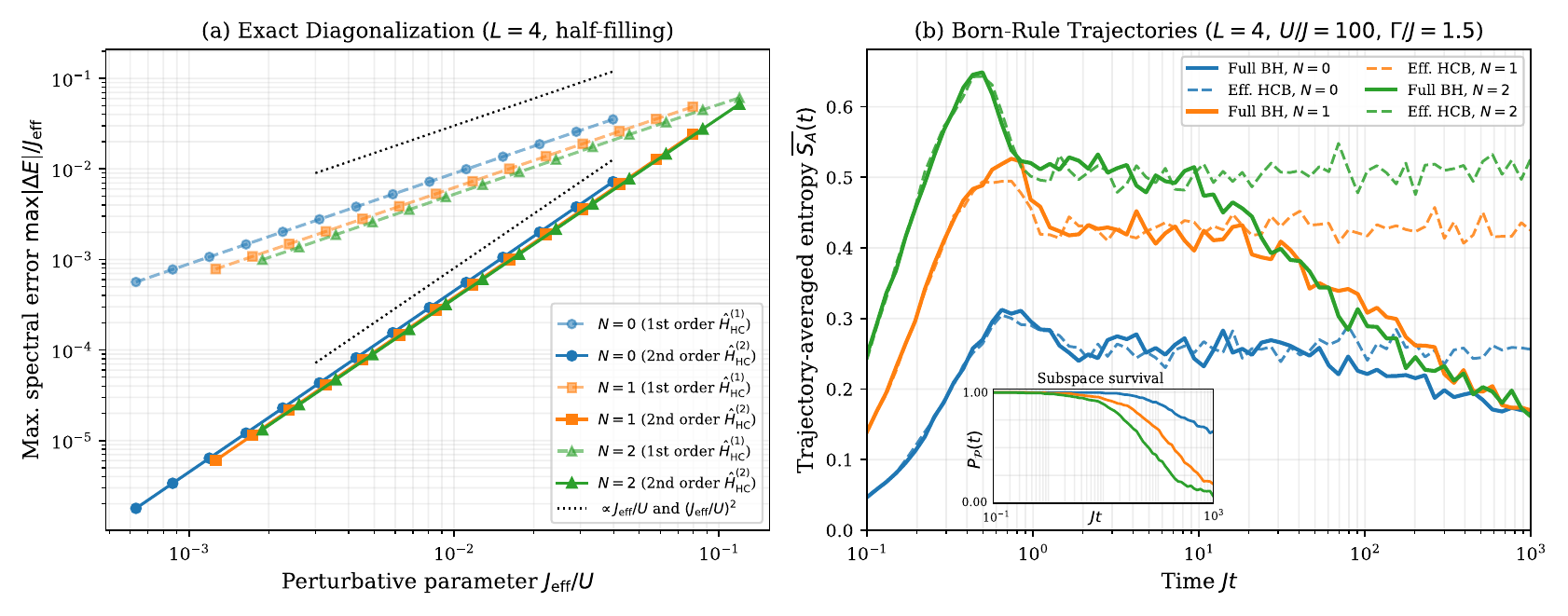} \caption{Numerical benchmarks for a homogeneous open half-filled $L=4$ Bose-Hubbard chain ($\sum_{j=1}^L n_j = LN + L/2$, $J=1$). (a)~Exact diagonalization comparing the first-order ($\hat{H}_{\textnormal{HC}}^{(1)}$ [Eq.~\eqref{eq:BH_HCB}], dashed) and second-order ($\hat{H}_{\textnormal{HC}}^{(2)}$ [Eqs.~\eqref{eq:BH_HCB_2order}-\eqref{eq:BH_HCB_Eb}], solid) effective hard-core Hamiltonians against the $\mathcal{P}$-subspace eigenstates [Eq.~\eqref{eq:H_PQ_decomposition}] of the full Bose-Hubbard Hamiltonian $\hat{H}$ [Eq.~\eqref{H_BH}] for $N=0,1,2$; the maximum mean-subtracted spectral error $\max|\Delta E|/J_{\textnormal{eff}}$ confirms the expected $\mathcal{O}(J_{\textnormal{eff}}/|U|)$ and $\mathcal{O}((J_{\textnormal{eff}}/U)^2)$ scalings (dotted guide lines). (b)~Stochastic Born-rule quantum-jump simulation (unraveling the local density-monitoring Lindblad dynamics of Eq.~\eqref{eq:averaged_density_matrix_equation_1}) for $U/J = 100$ and $\Gamma/J = 1.5$: pure states initialized in $\ket{N+1,N,N+1,N}$ evolve unitarily under $\hat{H}$ [Eq.~\eqref{H_BH}, solid] or $\hat{H}_{\textnormal{HC}}^{(1)}$ [Eq.~\eqref{eq:BH_HCB}, dashed] interspersed with Poissonian projective occupation measurements $\hat{P}_{j,n}$ at rate $\Gamma$ per site sampled via Born's rule, yielding the quenched trajectory-averaged half-chain von Neumann entropy $\overline{S_A}(t)$ [Eq.~\eqref{eq:replica_von_neumann}, averaged over $500$ trajectories]. Increasing $N$ elevates the prethermal plateau via $J_{\textnormal{eff}} = (N+1)J$, whereas late-time leakage out of $\mathcal{P}$ for $t \gtrsim \tau_{\textnormal{sub}}$ [Eq.~\eqref{eq:tau_sub_weak}], tracked in the inset by the subspace survival probability $P_{\mathcal{P}}(t) = 1 - \overline{\Tr(\hat{\Pi}_{\mathcal{Q}}\hat{\rho}_{\textnormal{traj}}(t))}$ [Eq.~\eqref{eq:leakage_Born_rule_limit}], drives off-resonant suppression and Zeno localization in the full bosonic Hilbert space. The Python simulation and Matplotlib plotting scripts used to generate this figure were developed and refactored with the assistance of Google Gemini (Gemini 4Hydrogen and 4Neon via Gemini Notebook; accessed November-December 2026), with all numerical routines, data, and visual elements independently verified by the authors.}
    \label{fig:benchmark_L4}
\end{figure*}

By contrast, Eq.~\eqref{eq:leakage_Born_rule_limit} does not carry over directly to the unnormalized $R=2$ replicated generator $\mathcal{L}^{(2)}$ in Eq.~\eqref{eq:Liouvillian_vectorized_replicated}. In the two-replica representation, the target subspace in the vectorized four-fold Hilbert space is $\mathcal{P}^{(2)} = \mathcal{P}^{\otimes 4}$ (corresponding to two-copy operators supported on $\mathcal{P}^{\otimes 2}$), and transitions into its complement $\mathcal{Q}^{(2)}$ are driven by the inter-subspace hopping superoperator $\mathcal{L}_{V_U}^{(2)}$ in Eq.~\eqref{eq:L_VU}. Although the non-Hermitian Schrieffer-Wolff transformation in Sec.~\ref{sec:perturbative_monitoring} shows that the off-diagonal matrix elements in Eq.~\eqref{eq:S_L_SW_large_anharmonicity} are suppressed by both the anharmonicity gap $i(E_A-E_B) \approx \pm iU$ and the dissipative penalty $(d_A-d_B)\Gamma$, $\mathcal{L}^{(2)}$ is non-trace-preserving and weights conditional trajectories by $p_{\mathbf{m}|\mathcal{T}}^2$ rather than their physical Born probabilities $p_{\mathbf{m}|\mathcal{T}}$ \cite{bao20, poboiko2023}. Because $\mathcal{L}^{(2)}$ projects out cross-outcome jumps between the two copies, the replicated norm $\Tr[\tilde{\rho}^{(2)}(t)] = \mathbb{E}_{\mathcal{T}}\!\left[\sum_{\mathbf{m}} p_{\mathbf{m}|\mathcal{T}}^2\right]$ decays exponentially at a rate set by the lowest real eigenvalue of $\mathcal{L}^{(2)}$ in each sector: let $\alpha_{\mathcal{P}}$ and $\alpha_{\mathcal{Q}}$ denote the lowest norm-decay rates inside $\mathcal{P}^{(2)}$ and $\mathcal{Q}^{(2)}$, respectively. Every resonant hopping bond generates local occupation fluctuations and measurement-outcome uncertainty, increasing this decay rate; inhomogeneous or bunched configurations in $\mathcal{Q}^{(2)}$, whose hopping is suppressed by the anharmonicity barrier $|U|$, produce more deterministic outcomes and therefore exhibit strictly slower norm decay than active configurations in $\mathcal{P}^{(2)}$ ($\alpha_{\mathcal{Q}} < \alpha_{\mathcal{P}}$). Under the unprojected evolution $e^{-\mathcal{L}^{(2)} t}$, any small perturbative admixture $\epsilon \sim (J_{\textnormal{eff}}/|U|)^k$ into $\mathcal{Q}^{(2)}$ decays as $\epsilon\,e^{-\alpha_{\mathcal{Q}} t}$ while the intra-subspace weight decays faster as $e^{-\alpha_{\mathcal{P}} t}$. Their ratio grows exponentially as $\epsilon\,e^{(\alpha_{\mathcal{P}}-\alpha_{\mathcal{Q}})t}$, overtaking the intra-subspace component on a logarithmic timescale
\begin{equation}
    t_*^{(2)} \sim \frac{\ln(|U|/J_{\textnormal{eff}})}{\alpha_{\mathcal{P}} - \alpha_{\mathcal{Q}}}.
\end{equation}

Importantly, $t_*^{(2)}$ is a mathematical artifact of the $p_{\mathbf{m}|\mathcal{T}}^2$ replica weighting rather than a physical escape time of quantum trajectories, which remain confined to $\mathcal{P}$ up to $\tau_{\textnormal{sub}} \propto U^2$ by the exact Born-rule identity~\eqref{eq:leakage_Born_rule_limit}. This justifies projecting out $\mathcal{Q}^{(2)}$ prior to evaluating the $R=2$ analytical benchmark: within the projected intra-subspace generator $\mathcal{L}_{\mathrm{eff}}^{(2)} = \mathcal{P}^{(2)}\mathcal{L}_{\textnormal{SW}}^{(2)}\mathcal{P}^{(2)}$, which captures the $R=2$ replica statistics of the isolated prethermal subspace valid for physical trajectories up to $t \ll \tau_{\textnormal{sub}}$, fast intra-subspace modes decay on $\tau_{\textnormal{rel}}$, pinning the dynamics to the lowest-lying right eigenstate $\kett{\tilde{\rho}_{\textnormal{qss}}^{(2)}}$ of $\mathcal{L}_{\mathrm{eff}}^{(2)}$.

In summary, initializing the system in a state supported within $\mathcal{P}$ produces a two-stage relaxation hierarchy for both the unconditional density matrix ($R=1$) and the physical Born-rule ($R \to 1$) trajectory ensemble. Throughout the intermediate prethermal window, inter-subspace leakage is negligible and the unconditional evolution converges to a quasi-steady state confined to the initial anharmonicity subspace,
\begin{align}
    \kett{\rho_{\textnormal{qss}}^{(1)}} \approx e^{-\mathcal{L}^{(1)}t}\kett{\rho(0)}, \qquad \tau_{\textnormal{rel}} \ll t \ll \tau_{\textnormal{sub}},
\end{align}
with individual Born-rule trajectories likewise remaining within $\mathcal{P}$ for $t \ll \tau_{\textnormal{sub}}$ (while the projected $R=2$ generator $\mathcal{L}_{\mathrm{eff}}^{(2)}$ relaxes to its quasi-stationary right ground state $\kett{\tilde{\rho}_{\textnormal{qss}}^{(2)}}$ once intra-subspace modes decay). At asymptotically long times ($t \gg \tau_{\textnormal{sub}}$ for Born-rule trajectories and the unconditional state, or $t \gtrsim t_*^{(2)}$ for the unprojected $R=2$ generator $\mathcal{L}^{(2)}$), measurement-assisted leakage drives relaxation toward the steady state spanning the full Hilbert space $\mathcal{P} \oplus \mathcal{Q}$ [Fig. \ref{fig:schematic}B].

Figure~\ref{fig:benchmark_L4} benchmarks our analytical predictions on a homogeneous, open, half-filled $L=4$ chain ($\sum_{j=1}^L n_j = LN + L/2$, bare hopping $J = 1$). In panel~(a), exact diagonalization of the full Bose-Hubbard Hamiltonian $\hat{H}$ [Eq.~\eqref{H_BH}] in the complete fixed-particle-number Fock space confirms that the second-order effective Hamiltonian $\hat{H}_{\textnormal{HC}}^{(2)}$ [Eqs.~\eqref{eq:BH_HCB_2order}-\eqref{eq:BH_HCB_Eb}] reduces the maximum spectral error within the targer subspace $\mathcal{P}$ [Eq.~\eqref{eq:H_PQ_decomposition}] from $\mathcal{O}(J_{\textnormal{eff}}/|U|)$ (obtained from the first-order model $\hat{H}_{\textnormal{HC}}^{(1)}$ [Eq.~\eqref{eq:BH_HCB}]) to $\mathcal{O}((J_{\textnormal{eff}}/U)^2)$ across background occupations $N=0,1,2$. Panel~(b) simulates the continuous-time Born-rule quantum-jump unraveling of the local occupation-monitoring protocol introduced in Secs.~\ref{sec:density_monitoring} and~\ref{sec:replicated_monitoring} [whose unconditional average obeys the Lindblad equation~\eqref{eq:averaged_density_matrix_equation_1}]: starting from the N\'eel-like product state $\ket{N+1,N,N+1,N} \in \mathcal{P}$, each pure-state trajectory evolves unitarily under $e^{-i\hat{H}t}$ [Eq.~\eqref{H_BH}] or $e^{-i\hat{H}_{\textnormal{HC}}^{(1)}t}$ [Eq.~\eqref{eq:BH_HCB}], interrupted by Poisson-distributed local projective occupation measurements $\hat{P}_{j,n}$ occurring at rate $\Gamma$ per site (total rate $L\Gamma$), with measurement outcomes sampled according to Born's rule $p_{j,n} = \bra{\psi}\hat{P}_{j,n}\ket{\psi}$. Averaging the half-chain von Neumann entanglement entropy $\overline{S_A}(t)$ [Eq.~\eqref{eq:replica_von_neumann}] over $500$ independent trajectories confirms that, within the prethermal window, $\overline{S_A}(t)$ saturates to a quasi-stationary plateau that rises monotonically with $N$: because coherent tunneling is Bose-enhanced as $J_{\textnormal{eff}} = (N+1)J$, increasing $N$ lowers the effective measurement-to-hopping ratio $\Gamma/J_{\textnormal{eff}}$ and closely tracks the effective hard-core dynamics as long as the subspace survival probability $P_{\mathcal{P}}(t) = 1 - \overline{\Tr(\hat{\Pi}_{\mathcal{Q}}\hat{\rho}_{\textnormal{traj}}(t))}$ [Eq.~\eqref{eq:leakage_Born_rule_limit}] remains close to unity. At later times ($t \gtrsim \tau_{\textnormal{sub}}$ [Eq.~\eqref{eq:tau_sub_weak}]), inter-subspace leakage depletes $P_{\mathcal{P}}(t)$ and trajectories explore off-resonant Fock configurations suppressed by large interaction gaps $\Delta E \sim |U|$ and localized by continuous monitoring, causing $\overline{S_A}(t)$ to fall below the hard-core plateau. The Python scripts implementing the exact diagonalization benchmarks, the Born-rule quantum-jump trajectory simulations, and the evaluation of the analytical regime boundaries were developed, debugged, and refactored with the assistance of Google Gemini (Gemini 4Hydrogen and 4Neon via Gemini Notebook; accessed November-December 2026). All Hamiltonians, Hilbert-space truncations, measurement jump operators, and convergence checks in the code were directed, inspected, and independently verified by the authors against analytical limits and exact small-system spectra.

\section{Hard-core bosons effective dynamics in the large-$|U|$ regime}\label{sec:hard_core_bosons_model}
In Sec.~\ref{sec:quasi_steady_state}, we established that initializing the system in a strongly anharmonic subspace $\mathcal{P}$ produces a prethermal window $\tau_{\textnormal{rel}} \ll t \ll \tau_{\textnormal{sub}}$ in which intra-subspace relaxation completes while inter-subspace leakage remains negligible. Within this window, both the unconditional density matrix ($R=1$) and physical Born-rule trajectories ($R \to 1$) remain confined to $\mathcal{P}$, and the projected $R=2$ generator $\mathcal{L}_{\mathrm{eff}}^{(2)}$ relaxes to its quasi-stationary right ground state. In the large-$|U|$ limit, virtual excursions into $\mathcal{Q}$ are further suppressed, reducing the intra-subspace dynamics to the first-order effective hard-core boson Hamiltonian $\hat{H}_{\textnormal{HC}}^{(1)}$ [Eq.~\eqref{eq:BH_HCB}] and its corresponding two-replica generator $\mathcal{L}_{\textnormal{HC}}^{(2)}$ [Eq.~\eqref{eq:L_eff_2_total}].

\subsection{Validity bounds and prethermal sub-regimes}

Truncating $\mathcal{L}_{\mathrm{eff}}^{(2)} = \mathcal{L}_{\textnormal{HC}}^{(2)} + \delta\mathcal{L}^{(2)}$ to $\mathcal{L}_{\textnormal{HC}}^{(2)}$ requires the second-order correction $\delta\mathcal{L}^{(2)}$ [Eq.~\eqref{eq:deltaL2_sum_replicas}] to remain negligible relative to the intra-subspace kinetic and dissipative scales. For a macroscopic background occupation $N \gg 1$, each inter-subspace hop $\hat{V}_U^{(r)}$ scales as $\mathcal{O}(NJ)$, so the numerator of $\delta\mathcal{L}^{(2)}$ scales as $\mathcal{O}(N^2 J^2)$, while its virtual denominators have magnitude $\sqrt{U^2 + (\Delta d\,\Gamma)^2}$ with $|\Delta d| \in \{0, 1, 2\}$ [Eq.~\eqref{eq:dA_minus_dB_rule}]. In worst-case misaligned channels ($\Delta d = 0$), monitoring provides no Zeno suppression and the denominator is bounded below by $|U|$, limiting the amplitude of $\delta\mathcal{L}^{(2)}$ (as well as the single-copy second-order Hamiltonian corrections in Eq.~\eqref{eq:BH_HCB_2order}) to $\mathcal{O}(N^2 J^2 / |U|)$. Keeping virtual admixtures and second-order corrections small relative to $J_{\textnormal{eff}} \sim NJ$ therefore requires the intensive hard-core bound
\begin{equation}
    \frac{NJ}{|U|} \ll 1,
    \label{eq:validity_condition_HC}
\end{equation}
together with the condition from Sec.~\ref{sec:quasi_steady_state_density} that measurement broadening does not bridge the interaction gap,
\begin{equation}
    \frac{\Gamma}{|U|} \ll 1.
    \label{eq:validity_condition_Gamma}
\end{equation}

These intensive operator-truncation criteria must be distinguished from the global state-fidelity bound across an $L$-site chain. Because $\mathcal{L}_{\textnormal{HC}}^{(2)}$ and $\delta\mathcal{L}^{(2)}$ are both extensive sums of local bond operators, $L$ cancels in Eqs.~\eqref{eq:validity_condition_HC}-\eqref{eq:validity_condition_Gamma}. By contrast, the Schrieffer-Wolff rotation $e^{-\mathcal{S}^{(2)}}$ dresses all $\mathcal{O}(L)$ bonds independently, so bounding the total virtual weight $\|\mathcal{S}^{(2)}\kett{A^{(2)}}\|^2$ outside $\mathcal{P}^{(2)}$ imposes
\begin{equation}
    \frac{L N^2 J^2}{U^2 + (\Delta d\,\Gamma)^2} \ll 1.
    \label{eq:global_validity_condition}
\end{equation}
For fully replica-aligned states $\kett{a,a,a,a^{(2)}}$ ($d_A = 0$), every virtual hop breaks alignment on both active sites ($|\Delta d| = 2$), giving $L N^2 J^2 / (U^2 + 4\Gamma^2) \ll 1$; for partially misaligned states ($d_A \ge 2$), $\Delta d = 0$ channels also enter, tightening the state-independent global bound to $L N^2 J^2 / U^2 \ll 1$ (under Eq.~\eqref{eq:validity_condition_Gamma}, both reduce parametrically to $L N^2 J^2 / U^2 \ll 1$). Nevertheless, even when global state fidelity degrades as $L \to \infty$, local observables and effective intra-subspace dynamics remain accurately captured throughout the prethermal plateau provided Eqs.~\eqref{eq:validity_condition_HC}-\eqref{eq:validity_condition_Gamma} hold.

Finally, preserving the free-fermion integrability of $\hat{H}_{\textnormal{HC}}^{(1)}$ inside the prethermal plateau imposes a third, stricter condition. Although the second-order nearest-neighbor interaction $\epsilon_{\textnormal{int}}^{(2)} \sim -3N^2 J^2 / U$ [Eq.~\eqref{eq:BH_HCB_Eint}], next-nearest-neighbor hopping $J_{\textnormal{lr}}^{(2)} \sim -N^2 J^2 / U$ [Eq.~\eqref{eq:BH_HCB_Jlr}], and subleading density-assisted tunneling $\epsilon_{\textnormal{tun}}^{(2)} \sim -2NJ^2/U$ [Eq.~\eqref{eq:BH_HCB_Etunnel}] are all small compared to $J_{\textnormal{eff}}$ under Eq.~\eqref{eq:validity_condition_HC}, they generate four-fermion interactions under a Jordan-Wigner transformation (specifically, $\epsilon_{\textnormal{int}}^{(2)}\hat{n}_j^c \hat{n}_{j+1}^c$ and a correlated-hopping term $-(2J_{\textnormal{lr}}^{(2)} + \epsilon_{\textnormal{tun}}^{(2)})(\hat{c}_j^\dagger \hat{n}_{j+1}^c \hat{c}_{j+2} + \text{H.c.})$). Keeping such interaction-induced non-Gaussian dynamics negligible on the monitoring timescale requires $\max\!\big(|\epsilon_{\textnormal{int}}^{(2)}|,\, |J_{\textnormal{lr}}^{(2)}|\big) \ll \Gamma$, i.e.,
\begin{equation}
    \frac{N^2 J^2}{|U|} \ll \Gamma.
    \label{eq:validity_condition_integrability}
\end{equation}
In the weakly monitored regime ($g = \Gamma / J_{\textnormal{eff}} \ll 1$), the ratio of these second-order couplings to $\Gamma$ scales as $(N^2 J^2 / |U|)/\Gamma \sim (NJ/|U|) g^{-1} \propto N^2$, and the coherent interaction timescale $\tau_{\textnormal{int}} \sim |U|/(N^2 J^2)$ is shorter than $\tau_{\textnormal{sub}} \sim U^2/(4L\Gamma N^2 J^2)$ whenever $L\Gamma \ll |U|$. Consequently, Eq.~\eqref{eq:validity_condition_integrability} splits the prethermal hard-core subspace ($N \ll |U|/J$) into two distinct regimes: an integrable (free-fermion) regime for $N \ll \sqrt{|U|\Gamma}/J$, whose weakly monitored window spans $\Gamma/J \ll N \ll \sqrt{|U|\Gamma}/J$ (and extends transiently to $t \ll \tau_{\textnormal{int}}$ at larger $N$), and a prethermal weakly interacting hard-core boson regime at larger occupations $\sqrt{|U|\Gamma}/J \lesssim N \ll |U|/J$, where second-order interactions become active inside the prethermal plateau whenever $L\Gamma \ll |U|$.

\begin{figure*}[t]
    \centering
    \includegraphics[width=0.8\linewidth]{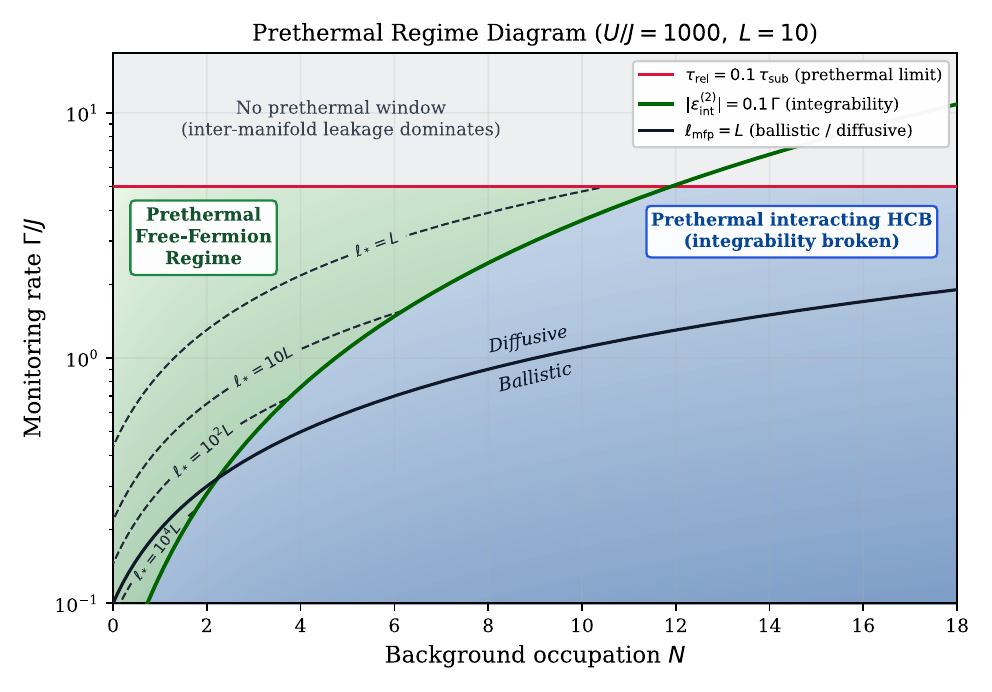}
    \caption{Prethermal regime diagram in the $(N, \Gamma/J)$ plane for $U/J = 1000$ and fixed chain length $L = 10$, with bare hopping $J$ and Bose-enhanced effective hopping $J_{\textnormal{eff}} = (N+1)J$ [Eq.~\eqref{eq:BH_HCB}]. Below the prethermal window boundary (solid red), illustrated by the representative threshold $\tau_{\textnormal{rel}} = 0.1\,\tau_{\textnormal{sub}}$ for $\tau_{\textnormal{rel}} \ll \tau_{\textnormal{sub}}$ using $\tau_{\textnormal{rel}}$ from Eq.~\eqref{eq:tau_rel_combined} and $\tau_{\textnormal{sub}}$ from Eq.~\eqref{eq:tau_sub_weak} [equivalently $L \ll L_{\max}$ in Eq.~\eqref{eq:L_max_bound}, within the regime of Eqs.~\eqref{eq:validity_condition_HC}-\eqref{eq:validity_condition_Gamma}], the system remains confined to the prethermal subspace $\mathcal{P}$ before inter-subspace heating sets in (shaded gray above); within the plotted range $0 \le N \le 18$, this horizontal threshold reflects the diffusive branch ($\Gamma = \sqrt{0.025}\,|U|/L^{3/2}$), whereas the ballistic prethermal cutoff $N_{\max} \sim |U|/(\sqrt{40L}\,J)$ lies at larger $N$. The solid dark green curve marks the free-fermion integrability threshold $|\epsilon_{\textnormal{int}}^{(2)}| = 0.1\,\Gamma$ [representing Eq.~\eqref{eq:validity_condition_integrability} using the dominant second-order coupling $\epsilon_{\textnormal{int}}^{(2)}$ from Eq.~\eqref{eq:BH_HCB_Eint}], separating the prethermal monitored free-fermion regime (shaded green, governed by $\hat{H}_{\textnormal{HC}}^{(1)}$ [Eq.~\eqref{eq:BH_HCB}] via Appendix~\ref{app:JW_transformation}) from the prethermal interacting hard-core boson regime (shaded blue), where the second-order terms of Eqs.~\eqref{eq:BH_HCB_2order}-\eqref{eq:BH_HCB_Eb} break integrability. Dashed contours indicate the free-fermion entanglement crossover length $\ell_* = e^{c J_{\textnormal{eff}}/\Gamma}$ (Sec.~\ref{sec:hard_core_bosons_model}, with $c = 1$) in units of $L = 10$ ($\ell_* = L, 10L, 10^2 L, 10^4 L$, corresponding to $10, 10^2, 10^3,$ and $10^5$ sites), separating logarithmic scaling ($\ell_* > L$, below $\ell_* = L$) from measurement-induced area-law localization ($\ell_* < L$, above it). The solid black line $\ell_{\textnormal{mfp}} = L$ ($\Gamma = J_{\textnormal{eff}}/L$) and the darker-to-lighter color gradient mark the crossover between the ballistic ($\tau_{\textnormal{rel}} \sim 1/\Gamma$) and diffusive ($\tau_{\textnormal{rel}} \sim L^2\Gamma/J_{\textnormal{eff}}^2$) unconditional relaxation branches of Eq.~\eqref{eq:tau_rel_combined}. The Python and Matplotlib scripts used to evaluate and plot the analytical boundaries, regime masks, and $\ell_*$ contours were developed and refined with the assistance of Google Gemini (Gemini 4Hydrogen and 4Neon via Gemini Notebook; accessed November-December 2026), with all formulas, parameter thresholds, and graphical elements verified and finalized by the authors.}
    \label{fig:regime_diagram}
\end{figure*}

\subsection{Prethermal entanglement dynamics and bosonic enhancement}
To connect with standard monitored lattice models, we consider half-filling of the excess excitations atop the uniform background $N$ [$N_T = L(N+1/2)$ for even $L$], contrasting the full bosonic Hilbert space of dimension $D_{N_T}=\binom{L(N+3/2)-1}{L(N+1/2)}$ against the restricted hard-core subspace $\mathcal{H}_{L/2} \subset \mathcal{P}$ of dimension $D_{L/2}=\binom{L}{L/2}$. For $\tau_{\textnormal{rel}} \ll t \ll \tau_{\textnormal{sub}}$, the unconditional ($R=1$) density matrix relaxes not to Eq.~\eqref{eq:averaged_density_steady_state}, but to the maximally mixed quasi-steady state within $\mathcal{H}_{L/2}$,
\begin{equation}
    \hat{\rho}_{\textnormal{qss}}= \frac{1}{D_{L/2}}\hat{I}_{L/2}=\frac{1}{D_{L/2}} \sum_{\textbf{n} \in \mathcal{H}_{L/2}} \ket{\textbf{n}} \bra{\textbf{n}},
    \label{eq:averaged_density_quasisteady_state}
\end{equation}
whose subsystem von Neumann entropy reflects purely classical mixing and is independent of $J_{\textnormal{eff}}$.

Along conditioned physical Born-rule ($R \to 1$) trajectories, by contrast, bosonic stimulation strongly reshapes entanglement dynamics. Within the integrable prethermal regime [Eqs.~\eqref{eq:validity_condition_HC}-\eqref{eq:validity_condition_Gamma} and~\eqref{eq:validity_condition_integrability}], each trajectory inside the prethermal window evolves under $\hat{H}_{\textnormal{HC}}^{(1)}$ interspersed with local projective density measurements $\hat{P}_{j,n}$, mapping exactly, trajectory by trajectory, onto continuously monitored spinless free fermions with hopping amplitude $J_{\textnormal{eff}} = (N+1)J$ via the Jordan-Wigner transformation (Appendix~\ref{app:JW_transformation}). 
In the unitary limit ($\Gamma = 0$), non-equilibrium Fock states develop volume-law entanglement $S_A \propto L$ \cite{calabrese2005, lauchli2008}. At any finite $\Gamma > 0$, although early numerical work suggested a Berezinskii-Kosterlitz-Thouless (BKT) transition between a logarithmic regime ($\Gamma / J_{\textnormal{eff}} \ll 1$) and a Zeno area-law phase ($\Gamma / J_{\textnormal{eff}} \gg 1$) \cite{alberton2021}, subsequent analytical and large-scale studies established asymptotic area-law localization beyond an exponentially large crossover length $\ell_* \sim e^{c J_{\textnormal{eff}}/\Gamma}$ [with $c = \mathcal{O}(1)$] \cite{poboiko2023, niederegger2026}. For $L \ll \ell_*$, entanglement scales logarithmically with a prefactor $\propto J_{\textnormal{eff}}/\Gamma$, crossing over to area-law scaling for $L \gg \ell_*$. Because $J_{\textnormal{eff}} = (N+1)J$ grows linearly with $N$, macroscopic background occupation directly lowers the effective measurement rate $g = \Gamma/J_{\textnormal{eff}}$, allowing excitations to delocalize coherently across many sites between measurements and pushing $\ell_*$ exponentially outward. Increasing $N$ thus shields trajectory-level entanglement against monitoring, extending logarithmic, BKT-like finite-size scaling to far larger chains and stronger rates $\Gamma$, even while the unconditional state $\overline{\rho}(t)$ collapses into the featureless mixture of Eq.~\eqref{eq:averaged_density_quasisteady_state}. As an exact analytical confirmation of this trend in the minimal two-site replicated system, Appendix~\ref{app:L2_entanglement_entropy} solves $\mathcal{L}_{\textnormal{HC}}^{(2)}$ for $L=2$ and shows that the $p_{\mathbf{m}|\mathcal{T}}^2$-weighted second R\'enyi entropy likewise increases monotonically with $J_{\textnormal{eff}}$ for any $\Gamma > 0$.

Across the prethermal phase diagram, two distinct regimes then govern the observable entanglement behavior. First, within the integrable window [Eq.~\eqref{eq:validity_condition_integrability}], extensive leakage does not alter the functional form of $\ell_* \sim e^{c J_{\textnormal{eff}}/\Gamma}$, but comparing its exponential growth with $N$ against the algebraic ceiling $L_{\max}$ in Eq.~\eqref{eq:L_max_bound} distinguishes two cases: for $\ell_* \lesssim L_{\max}$, the full logarithmic-to-area-law crossover unfolds within $\mathcal{P}$, whereas for $\ell_* \gg L_{\max}$, every chain confined to $\mathcal{P}$ exhibits unbroken logarithmic scaling throughout the prethermal plateau. Second, once $N$ exceeds the integrability bound ($\sqrt{|U|\Gamma}/J \lesssim N \ll |U|/J$), any chain confined to the prethermal plateau ($L \ll L_{\max}$) automatically satisfies $L\Gamma \ll |U|$ (hence $\tau_{\textnormal{int}} \ll \tau_{\textnormal{sub}}$), so the second-order terms in Eq.~\eqref{eq:BH_HCB_2order} break free-fermion integrability inside the prethermal window. In an isolated interacting one-dimensional chain, four-fermion interactions break the continuous Gaussian replica symmetry down to discrete replica permutations and can stabilize volume-law entanglement below an interaction-dependent critical monitoring rate $\Gamma_c$ \cite{fuji2020, tang2020, doggen2022}. Here, however, two caveats preclude interpreting this regime as a genuine thermodynamic-limit ($L \to \infty$, $t \to \infty$) volume-law phase at fixed finite $|U|$: first, inter-subspace leakage restricts intra-subspace confinement to $t \ll \tau_{\textnormal{sub}}$ and $L \ll L_{\max}$; second, the second-order interactions remain perturbatively weak relative to the effective bandwidth ($|\epsilon_{\textnormal{int}}^{(2)}|/J_{\textnormal{eff}} \sim 3NJ/|U| \ll 1$). While the coherent interaction length $\ell_{\textnormal{int}} \sim J_{\textnormal{eff}}\tau_{\textnormal{int}} \sim J_{\textnormal{eff}}/|\epsilon_{\textnormal{int}}^{(2)}| \sim |U|/(3NJ)$ lies well below the ballistic prethermal ceiling $L_{\max} \sim U^2/(4J_{\textnormal{eff}}^2)$, the perturbative two-body inelastic scattering length $\ell_{\textnormal{scatt}} \sim J_{\textnormal{eff}}^2/(\epsilon_{\textnormal{int}}^{(2)})^2 \sim U^2/(9N^2 J^2)$ is parametrically comparable to $L_{\max}$ in the ballistic branch (and exceeds the diffusive ceiling $(|U|/(2\Gamma))^{2/3}$ for $NJ \ll |U|^{2/3}\Gamma^{1/3}$). Thus, exceeding Eq.~\eqref{eq:validity_condition_integrability} marks the breakdown of the free-fermion $\ell_*$ scaling and opens a weakly interacting prethermal window that may support finite-size prethermal volume-law scaling at sufficiently weak monitoring ($\Gamma < \Gamma_c$), though determining its precise extent prior to inter-subspace leakage requires dedicated numerical or interacting field-theoretic analysis.

Figure~\ref{fig:regime_diagram} summarizes the resulting dynamical phase diagram in the $(N, \Gamma/J)$ plane. Below the prethermal ceiling ($\tau_{\textnormal{rel}} \ll \tau_{\textnormal{sub}}$) and to the left of the integrability-breaking threshold ($|\epsilon_{\textnormal{int}}^{(2)}| \ll \Gamma$) lies the prethermal monitored free-fermion regime, where quantum trajectories remain confined to $\mathcal{P}$ throughout $\tau_{\textnormal{rel}} \ll t \ll \tau_{\textnormal{sub}}$ and map onto continuously monitored spinless free fermions with Bose-enhanced hopping $J_{\textnormal{eff}} = (N+1)J$. Within this region, the entanglement crossover scale $\ell_* = e^{c J_{\textnormal{eff}}/\Gamma}$ separates logarithmic entanglement growth ($\ell_* \gtrsim L$) from Zeno area-law saturation ($\ell_* \lesssim L$); increasing the background occupation $N$ drives $\ell_*$ exponentially upward, thereby protecting logarithmic entanglement scaling up to substantially larger system sizes or stronger monitoring rates. Inside the same prethermal regime, the mean-free-path condition $\ell_{\textnormal{mfp}} = L$ ($\Gamma = J_{\textnormal{eff}}/L$) separates ballistic ($\tau_{\textnormal{rel}} \sim 1/\Gamma$) from diffusive ($\tau_{\textnormal{rel}} \sim L^2\Gamma/J_{\textnormal{eff}}^2$) unconditional relaxation. Above the prethermal ceiling, inter-subspace leakage outpaces intra-subspace relaxation so no well-separated prethermal plateau forms; conversely, to the right of the integrability-breaking boundary (while still below the prethermal ceiling, where $L\Gamma \ll |U|$ ensures $\tau_{\textnormal{int}} \ll \tau_{\textnormal{sub}}$), second-order couplings become comparable to or stronger than $\Gamma$, breaking free-fermion integrability and placing the system in a prethermal weakly interacting hard-core boson regime where the free-fermion $\ell_*$ scaling no longer applies (and where finite-size prethermal volume-law scaling may emerge at sufficiently weak monitoring $\Gamma < \Gamma_c$, while Zeno area-law localization persists at stronger monitoring) [Fig. \ref{fig:schematic}B].

\section{Discussion and conclusions}\label{sec:discussion}
We have shown that preparing a homogeneous, macroscopically excited background in a continuously monitored Bose-Hubbard chain with strong on-site anharmonicity selectively amplifies coherent (unitary) hopping over local (non-unitary) dephasing, creating a dichotomy between unconditional and trajectory-conditioned physics. Applying a non-Hermitian Schrieffer-Wolff transformation for $|U| \gg NJ, \Gamma$ maps intra-subspace excitations onto an effective interacting hard-core boson model (and, via a Jordan-Wigner mapping, onto spinless free fermions at zeroth order) with a Bose-enhanced hopping amplitude $J_{\textnormal{eff}} = (N+1)J$. Increasing $N$ drives the chain from classical diffusion ($L \gg J_{\textnormal{eff}}/\Gamma$, relaxation time $\tau_{\textnormal{rel}} \sim L^2\Gamma/J_{\textnormal{eff}}^2$) into coherent ballistic transport ($L \ll J_{\textnormal{eff}}/\Gamma$, transit time $t_{\textnormal{bal}} \sim L/J_{\textnormal{eff}}$). For the unconditional state $\overline{\rho}(t)$, this larger hopping widens the Liouvillian gap in the diffusive regime until it saturates at $\Delta_{\mathcal{L}} \sim \Gamma$ in the ballistic regime; thus, while $N$ cannot delay global decoherence beyond $\tau_{\textnormal{rel}} \sim 1/\Gamma$, it still allows ballistic transit ($t_{\textnormal{bal}} \ll \tau_{\textnormal{rel}}$) to finish before decoherence completes. For the conditional states along individual Born-rule ($R \to 1$) trajectories, by contrast, rescaling time as $\tau = J_{\textnormal{eff}} t$ within the leading-order hard-core description leaves entanglement dynamics controlled solely by the ratio $g = \Gamma / J_{\textnormal{eff}}$. Increasing $N$ therefore acts as an effective reduction of $\Gamma$, pushing the free-fermion crossover length $\ell_* \sim e^{c J_{\textnormal{eff}}/\Gamma}$ between logarithmic scaling ($L \ll \ell_*$) and Zeno area-law localization ($L \gg \ell_*$) \cite{poboiko2023, niederegger2026} to exponentially larger chains. This free-fermion scaling holds strictly for $NJ \ll \sqrt{|U|\Gamma}$ (and transiently for $t \ll \tau_{\textnormal{int}}$), whereas for $\sqrt{|U|\Gamma} \lesssim NJ \ll |U|$ second-order couplings break free-fermion integrability inside the prethermal window. This invalidates the free-fermion $\ell_*$ description and opens a weakly interacting prethermal regime that may support finite-size prethermal volume-law scaling for $\Gamma < \Gamma_c$ within the prethermal ceiling $L \ll L_{\max}$.

Conceptually, this protected entanglement characterizes a long-lived prethermal regime rather than the true $t \to \infty$ steady state. Because local monitoring breaks energy conservation and induces measurement-assisted tunneling across the interaction barrier, the hard-core constraint eventually fails at $t \gg \tau_{\textnormal{sub}}$. Nevertheless, for chains within the algebraic length ceiling $L \ll L_{\max}$ [Eq.~\eqref{eq:L_max_bound}], the hierarchy $\tau_{\textnormal{rel}} \ll t \ll \tau_{\textnormal{sub}}$ opens a parametrically broad plateau in which physical trajectories remain confined to $\mathcal{P}$ (and the projected $R=2$ benchmark settles into its quasi-stationary right ground state). This complements recent work on prethermal non-ergodicity in monitored circuits \cite{sun2025}: whereas disorder-induced localization there is destabilized by rare measurements, our plateau is sustained by an interaction blockade under continuous monitoring. Moreover, within the integrable window, the competition between the exponential growth of $\ell_*$ with $N$ and the algebraic scaling of $L_{\max}$ with $|U|$ determines whether the full logarithmic-to-area-law crossover ($\ell_* \lesssim L_{\max}$) or an unbroken prethermal logarithmic window ($\ell_* \gg L_{\max}$) is observed prior to inter-subspace leakage.

Crucially, this entanglement protection relies on particle-number-conserving density monitoring \cite{poletti2012, buchhold2021} rather than particle loss \cite{kordas2015, goto2020}. Notably, particle-exchange dissipation carries the same bosonic stimulation factor ($\gamma_{\textnormal{loss}} \sim \kappa N$), canceling the enhancement in $\gamma_{\textnormal{loss}}/J_{\textnormal{eff}}$ while directly depleting $\mathcal{P}$. Under local density monitoring, however, the uniform background $N$ acts proportionally to the identity inside $\mathcal{P}$ and drops out of the measurement backaction, keeping the intra-subspace dephasing rate $\gamma_{\textnormal{deph}} = 2\Gamma$ independent of $N$ while $N$ enters dissipative timescales only indirectly through faster diffusive relaxation of $\overline{\rho}(t)$ and second-order inter-subspace leakage ($\propto L\Gamma N^2 J^2/U^2$, which imposes the ballistic ceiling $N \ll |U|/(2\sqrt{L}J)$ alongside the intensive hard-core bound $N \ll |U|/J$). This distinguishes our mechanism from two-body-loss Zeno blockades that suppress dissipation inside a unit-filled subspace \cite{goto2020}, post-selected no-click condensation in free bosonic lattices \cite{komissarov2026}, and defect or domain-wall dynamics on low-filling backgrounds evolving at bare kinetic scales \cite{ribes2023, halimeh2014, boesl2024}: here, an energetic blockade confines the dynamics while full stochastic monitoring remains active at the Bose-enhanced scale $J_{\textnormal{eff}}$.

Our modeling of a noisy environment as continuous projective measurements is rooted in stochastic unraveling \cite{wiseman2009, daley2014} and emergent classicality \cite{zurek2009, brandao2015, foti2019}, wherein a macroscopic classicalized environment reduces to a pointer-basis measure-and-prepare channel \cite{foti2019}. This also clarifies how classicality enters compared to standard semiclassical limits of the Bose-Hubbard model ($N \to \infty$ at fixed $UN/J$, where $\hbar_{\textnormal{eff}} \sim 1/N \to 0$ collapses pure states onto classical nonlinear fields \cite{milburn1997, polkovnikov2003, hiller2006, graefe2007, chuchem2010, zibold2010, buric2011, veksler2015}), three-dimensional mean-field dynamics \cite{tang2026}, and infinite-range or few-mode systems \cite{delmonte2025, li2025}. Our inverted hierarchy $|U|/J \gg N \gg 1$ keeps $|U| \gg J_{\textnormal{eff}}$, preventing c-number field collapse and quantizing local fluctuations to $\{|N\rangle, |N+1\rangle\}$; classicality thus arises solely from discarding the environmental measurement record. Thermodynamically, although uniform occupations minimize the convex on-site interaction energy \cite{fisher1989}, suppressing thermal defects while populating the subspace $\mathcal{P}$ uniformly restricts canonical preparation of the maximally mixed intra-subspace state to $J_{\textnormal{eff}} \ll k_B T \ll |U|/\ln L$ \cite{gerbier2007} (or negative effective temperatures for $U < 0$ \cite{braun2013}). Because such a thermal state is already maximally mixed inside $\mathcal{P}$, accessing pure conditional trajectories requires either an initial Fock readout or a purification time shorter than $\tau_{\textnormal{sub}}$ (readily met in the area-law regime, though slower in the logarithmic regime \cite{poboiko2023}).

Experimentally, practical constraints favor probing this Bose-enhancement mechanism at moderate fillings ($N \sim 2\text{-}5$) rather than strictly macroscopic $N$. In superconducting transmon arrays \cite{roushan2017, yan2019, wang2025}, the cosine potential hosts only $\sim 5\text{-}12$ bound states before the Bose-Hubbard description breaks down and charge dispersion grows, while typical ratios $|U|/J \sim 5\text{-}50$ limit the accessible hierarchy to moderate $N$, still sufficient for a pronounced $(N+1)$-fold speedup. In ultracold optical lattices \cite{bakr2009, sherson2010}, standard fluorescence microscopy projects occupations modulo $2$, while three-body recombination ($\propto N^3$) \cite{bloch2008} and multi-band mixing ($N|U|$ approaching the band gap) \cite{will2010} similarly favor low-to-moderate fillings combined with non-destructive dispersive or cavity-assisted readout. For quantum information processing, encoding qubits in excited Fock subspaces $\{|N\rangle, |N+1\rangle\}$, complementing multilevel transmon and qudit gate-speedup schemes \cite{basyildiz2023, wang2025}, accelerates exchange gates by $N+1$ without increasing physical couplings, lowering dephasing error per gate along monitored trajectories. Because $T_1$ loss scales as $\gamma_{\textnormal{loss}} \sim \kappa N$ and drives leakage from $\mathcal{P}$, this encoding is advantageous specifically in dephasing-dominated regimes ($\Gamma \gg \kappa$) for $1 < N \ll \min(|U|/J, \Gamma/\kappa)$, while remaining unsuitable for unmonitored idle storage where enhanced hopping speeds up diffusive scrambling.

At a speculative level, this dichotomy also raises an open question for open anharmonic models of biomolecular energy transport, including protein vibrational chains \cite{pouthier2003} and driven-dissipative molecular vibrations \cite{zhang2019}. Even without measurement readout, Bose-enhanced hopping shrinks the coherent transit time $t_{\textnormal{bal}} \sim L/J_{\textnormal{eff}}$ below the ballistic decoherence time $\tau_{\textnormal{rel}} \sim 1/\Gamma$, enabling short-chain ballistic transfer before solvent dephasing erases coherence. Moreover, downstream irreversible trapping, as in models of light-harvesting networks \cite{caruso2009}, or conformationally gated processes could transiently filter pathways that preserve trajectory-level coherence before global thermalization occurs. Broadly, our results establish bosonic exchange enhancement as a natural dynamical shield against measurement-induced localization, allowing trajectory-level entanglement to persist deep inside monitoring regimes where low-filling systems rapidly collapse into a classical Zeno phase.

For future work, several theoretical and experimental directions naturally emerge from this framework. Analytically, developing an effective continuum replica-Keldysh field theory, complemented by tensor-network simulations \cite{vidal03, Orus19, doggen2022}, would allow a quantitative characterization of the non-integrable prethermal window $\sqrt{|U|\Gamma} \lesssim NJ \ll |U|$, as well as extensions to two-dimensional lattices where Bose-enhanced hopping is expected to shift a genuine bulk measurement-induced critical point $\Gamma_c \propto (N+1)J$. Experimentally, testing this prethermal entanglement protection at moderate fillings ($N \sim 2\text{-}5$) on superconducting transmon processors with mid-circuit dispersive readout \cite{roushan2017, wang2025} provides an accessible near-term platform to observe bosonic shielding against measurement-induced localization.

\section*{Acknowledgments}
We thank Diego Frustaglia, Minna Patanen, Taneli Tolppanen, and Matti Silveri for useful discussions. This publication is part of the research and applied innovation project Quantum mechanics and biology: new theoretical frameworks and analytictechnical applications SOL2024-31572, co-financed by the “UE - Ministerio de Hacienda y Función Pública - Fondos Europeos - Junta de Andalucía – Consejería de Universidad, Investigación e Innovación”.

\section*{Data Availability}
The Python scripts and numerical data supporting the findings of this study are available from the authors upon request.

\section*{Conflicts of Interest}
The authors declare no competing interests.

\section*{AI Use Disclosure}
During the preparation of this manuscript, the authors used Google Gemini (Gemini 4 [4Hydrogen / 4Neon] via Gemini Notebook, Google Workspace for Education, University of Seville; accessed November-December 2026) to assist with: (i) checking and refining analytical derivations, including the second-order perturbative Schrieffer-Wolff expansion in the four-replica space, consistency checks of the $L=2$ replica-space spectrum, and verification of mathematical revisions; (ii) literature search and contextual comparison with related studies on monitored bosonic and fermionic systems; (iii) drafting, restructuring, and polishing portions of the manuscript text (including the Abstract, Introduction, Discussion, and Appendices) in LaTeX; and (iv) developing, debugging, and refactoring Python scripts for the numerical benchmarks and figure generation (Figs.~\ref{fig:schematic}-\ref{fig:regime_diagram}). All research questions, physical models, analytical frameworks, and scientific conclusions were conceived and directed by the authors. Every derivation, cited reference, numerical routine, and figure was independently reviewed, cross-checked, and verified by the authors, who take full responsibility for the accuracy and content of this work.

\appendix
\section{Schrieffer-Wolff transformation for effective intra-subspace dynamics}\label{app:SW_transformation}
In this appendix, we detail the Schrieffer-Wolff (SW) transformation applied to the Bose-Hubbard Hamiltonian of $L$ sites in Eq.~\eqref{H_BH}. Our goal is to construct an effective Hamiltonian that decouples hopping processes between distinct anharmonicity subspaces while retaining tunneling within the same subspace. We partition the Hamiltonian into $\hat{H}_0$, $\hat{V}_0$, and $\hat{V}_U$ as in Eqs.~\eqref{H_BH_H0}-\eqref{H_BH_VU}, where $\hat{V}_0$ generates intra-subspace tunneling and $\hat{V}_U$ mediates inter-subspace transitions. Applying a unitary transformation generated by an anti-Hermitian operator $\hat{S}$ ($\hat{S}^\dagger=-\hat{S}$) yields
\begin{align}
    \hat{H}_{\text{SW}} = e^{\hat{S}}\hat{H}e^{-\hat{S}} = \hat{H} + [\hat{S},\hat{H}] + \frac{1}{2!}[\hat{S},[\hat{S},\hat{H}]] + \cdots,
\end{align}
where $\hat{S}$ is chosen to satisfy
\begin{align}
    [\hat{S},\hat{H}_0]=-\hat{V}_{U},
\end{align}
thereby eliminating the direct first-order coupling between different anharmonicity subspaces. Keeping track of perturbative orders in $\lambda \sim NJ/|U| \ll 1$, we expand $\hat{H}_{\text{SW}}=\sum_{n=0}^\infty \hat{H}_{\text{SW}}^{(n)}$, with
\begin{align}
    (\lambda^0):& \ \hat{H}_{\text{SW}}^{(0)}=\hat{H}_0  \nonumber \\
    (\lambda^1):& \ \hat{H}_{\text{SW}}^{(1)}=\hat{V}_0 \nonumber\\
    (\lambda^2):& \ \hat{H}_{\text{SW}}^{(2)}=[\hat{S},\hat{V}_0]+\frac{1}{2}[\hat{S},\hat{V}_U] \nonumber\\
    \vdots
\end{align}

We determine $\hat{S}$ explicitly by evaluating the matrix elements $\braket{a|[\hat{S},\hat{H}_0]|b}=-\braket{a|\hat{V}_{U}|b}$ in the Fock basis, which yields
\begin{align}
    \braket{a|\hat{S}|b}=\frac{1}{E_a-E_b}\braket{a|\hat{V}_{U}|b}.
\end{align}
Summing over all nearest-neighbor bonds gives $\hat{S}=\sum_{j=1}^{L-1} \hat{S}_j$, where
\begin{widetext}
\begin{align}
    \hat{S}_j=&\sum_{n_j+1-n_{j+1}\neq 0} \frac{J\sqrt{(n_j+1)n_{j+1}}}{U[n_j-(n_{j+1}-1)]}\left(\ket{n_j+1,n_{j+1}-1}\bra{n_j,n_{j+1}}-\ket{n_j,n_{j+1}}\bra{n_j+1,n_{j+1}-1}\right) \nonumber \\
    =&\sum_{n_j,n_{j+1}} \frac{J\sqrt{(n_j+1)n_{j+1}}}{U[n_j-(n_{j+1}-1)]}\left(\ket{n_j+1,n_{j+1}-1}\bra{n_j,n_{j+1}} -\ket{n_j,n_{j+1}}\bra{n_j+1,n_{j+1}-1}\right)(1-\delta_{n_j+1,n_{j+1}})
\end{align}
\end{widetext}
where we have considered that all parameters are homogeneous.  We can also express it in terms of annihilation/creation operators
\begin{align}
    \hat{S}_j=& \hat{a}_j^\dagger\hat{a}_{j+1} \frac{J}{U[\hat{n}_j-(\hat{n}_{j+1}-1)]}(1-\delta_{\hat{n}_j+1,\hat{n}_{j+1}}) \nonumber\\
    &-  \hat{a}_j\hat{a}_{j+1}^\dagger\frac{J}{U[(\hat{n}_j-1)-\hat{n}_{j+1}] }(1-\delta_{\hat{n}_j,\hat{n}_{j+1}+1}) \nonumber\\
    =&\hat{a}_j^\dagger\hat{a}_{j+1} \frac{J}{U[\hat{n}_j-(\hat{n}_{j+1}-1)]}(1-\delta_{\hat{n}_j+1,\hat{n}_{j+1}}) \nonumber\\
    &-  \frac{J}{U[\hat{n}_j-(\hat{n}_{j+1}-1)]}\hat{a}_j\hat{a}_{j+1}^\dagger (1-\delta_{\hat{n}_j,\hat{n}_{j+1}+1}).
\end{align}
Projecting the rotated Hamiltonian onto the target subspace yields the effective intra-subspace Hamiltonian $\hat{H}_{\text{eff}}=\mathcal{P}\hat{H}_{\text{SW}}\mathcal{P}$. Although intermediate virtual processes populate states outside $\mathcal{P}$ up to an excitation order determined by the perturbation order, the $m$-fold commutators entering the Baker-Campbell-Hausdorff expansion $e^{\hat{S}}\hat{H}e^{-\hat{S}} = \sum_{m=0}^\infty \frac{1}{m!}[\hat{S},\dots[\hat{S},\hat{H}]]$ between Fock states $\ket{\mathbf{n}}, \ket{\mathbf{n}'} \in \mathcal{P}$ can be evaluated systematically via the nested-commutator identity $[\hat{A},[\hat{A}, \dots [\hat{A},\hat{B}]]]=\sum_{k=0}^m \binom{m}{k} (-1)^k\hat{A}^{m-k}\hat{B}\hat{A}^k$, where $\binom{m}{k}$ denotes the binomial coefficient (with higher-order terms in $\hat{S}$ included systematically when extending block-diagonalization beyond second order \cite{bravyi2011}).

\section{Replica formalism and entanglement entropies}\label{app:replica_formalism}
To evaluate trajectory-resolved entanglement properties within the effective hard-core boson subspace $\mathcal{P}$, we employ the two-replica formalism by evolving two identical copies of the system density matrix, $\kett{\tilde{\rho}^{(2)}(t)}$, averaged over all measurement outcomes \cite{bao20, bao21, martinvazquez23}. (Although we focus on homogeneous parameters throughout this work, weak site-to-site disorder sharing the same spatial mean yields the same effective dynamics up to first order in the parameter variance \cite{martinvazquez25}.) In vectorized notation, the replicated state evolves under the non-Hermitian generator $\mathcal{L}^{(2)}=\mathcal{L}_{M}^{(2)}+i(\mathcal{L}_{H_0}^{(2)}+\mathcal{L}_{V_0}^{(2)}+\mathcal{L}_{V_U}^{(2)})$ according to
\begin{equation}
    \kett{\tilde{\rho}^{(2)}(t)} = e^{-t\mathcal{L}^{(2)}}\kett{\tilde{\rho}^{(2)}(0)},
    \label{eq:L_replicated_state_equation}
\end{equation}
where $\mathcal{L}_{V_0}^{(2)}$ generates coherent intra-subspace hopping within $\mathcal{P}$ and $\mathcal{L}_{M}^{(2)}$ encodes projective local occupation measurements at rate $\Gamma$. As established in Sec.~\ref{sec:quasi_steady_state}, within the prethermal window $\tau_{\textnormal{rel}} \ll t \ll \tau_{\textnormal{sub}}$, after intra-subspace relaxation has completed but well before inter-subspace leakage occurs, all fast-decaying modes of the projected intra-subspace generator with larger decay rates $\mathrm{Re}(\lambda)$ are exponentially suppressed. Consequently, the quasi-stationary $R=2$ replica ensemble is uniquely governed by the slowest-decaying right eigenstate (effective ground state) $\kett{\tilde{\rho}_{\textnormal{qss}}^{(2)}}$ of the projected intra-subspace Liouvillian, representing the vectorized trajectory average $\kett{\tilde{\rho}_{\textnormal{qss}}^{(2)}} \propto \mathbb{E}_{\mathcal{T}}\!\left[\sum_{\mathbf{m}} p_{\mathbf{m}|\mathcal{T}}^2 \kett{\hat{\rho}_{\mathbf{m}|\mathcal{T}} \otimes \hat{\rho}_{\mathbf{m}|\mathcal{T}}}\right]$ over individual pure-state trajectories $\hat{\rho}_{\mathbf{m}|\mathcal{T}} = \ket{\psi_{\mathbf{m}|\mathcal{T}}}\bra{\psi_{\mathbf{m}|\mathcal{T}}}$.

Contracting $\kett{\tilde{\rho}_{\textnormal{qss}}^{(2)}}$ with $\braa{I^{(2)}}\mathcal{C}_A$ evaluates the $p_{\mathbf{m}|\mathcal{T}}^2$-weighted subsystem purity ratio, yielding the $R=2$ annealed second R\'enyi entropy
\begin{align}
    \tilde{S}_A^{(2)} &= -\log \frac{\brakett{I^{(2)}}{\mathcal{C}_A}{\tilde{\rho}_{\textnormal{qss}}^{(2)}}}{\braket{\braket{I^{(2)}|\tilde{\rho}_{\textnormal{qss}}^{(2)}}}}  \nonumber\\
    &= -\log \frac{\mathbb{E}_{\mathcal{T}}\!\left[\sum_{\mathbf{m}} p_{\mathbf{m}|\mathcal{T}}^2\,\mathrm{Tr}_A\!\left[\left(\mathrm{Tr}_B \hat{\rho}_{\mathbf{m}|\mathcal{T}}\right)^2\right]\right]}{\mathbb{E}_{\mathcal{T}}\!\left[\sum_{\mathbf{m}} p_{\mathbf{m}|\mathcal{T}}^2\right]}.
    \label{eq:replica_renyi}
\end{align}

Note that $\tilde{S}_A^{(2)}$ differs from both the Born-rule annealed entropy $-\log\mathbb{E}_{\mathcal{T}}\!\left[\sum_{\mathbf{m}} p_{\mathbf{m}|\mathcal{T}}\,\mathrm{Tr}_A[(\mathrm{Tr}_B\hat{\rho}_{\mathbf{m}|\mathcal{T}})^2]\right]$ and the quenched trajectory-averaged entropy $\overline{S_A^{(2)}} = -\mathbb{E}_{\mathcal{T}}\!\left[\sum_{\mathbf{m}} p_{\mathbf{m}|\mathcal{T}}\log\mathrm{Tr}_A[(\mathrm{Tr}_B\hat{\rho}_{\mathbf{m}|\mathcal{T}})^2]\right]$, which formally require the $R \to 1$ replica limit \cite{bao20, bao21}.

It is important to distinguish between two entropies of fundamentally different physical character: the trajectory-averaged conditional entanglement entropy $S_A^{\textnormal{cond}}=\overline{S_A}=\overline{S(\mathrm{Tr}_B \hat{\rho}_{\mathbf{m}|\mathcal{T}})}$ and the unconditional mixed-state entropy $S_A^{\textnormal{uncond}} = S(\mathrm{Tr}_B \overline{\rho})$. Equation~\eqref{eq:replica_renyi} directly probes the conditional entanglement (specifically, its second R\'enyi counterpart) because the partial swap $\mathcal{C}_A$ evaluates the reduced-state purity within each individual trajectory prior to ensemble averaging. Conversely, $S_A^{\textnormal{uncond}}$ is computed from the unconditional density matrix $\overline{\rho} = \overline{\ket{\psi_{\mathbf{m}|\mathcal{T}}}\bra{\psi_{\mathbf{m}|\mathcal{T}}}}$ obtained by discarding the measurement record. Within the prethermal window $\tau_{\textnormal{rel}} \ll t \ll \tau_{\textnormal{sub}}$, $\overline{\rho}$ relaxes to the maximally mixed state $\hat{\rho}_{\textnormal{qss}} = \hat{I}_{\mathcal{P}}/D_{\mathcal{P}}$ over the $D_{\mathcal{P}} = \binom{L}{N_T - NL}$ hard-core configurations within $\mathcal{P}$. For any $\Gamma > 0$, $S_A^{\textnormal{uncond}}$ therefore reflects classical statistical uncertainty across the accessible subspace rather than quantum entanglement (yielding, for example, $S_A^{\textnormal{uncond}} = \log 2$ for $L=2$ at half-filling). Finally, we define the measurement-induced entropy gap $\Delta S_A = S_A^{\textnormal{uncond}} - \overline{S_A}$, which isolates the classical Shannon entropy generated by averaging over unobserved measurement outcomes. Whereas $\Delta S_A = 0$ in the unitary limit ($\Gamma = 0$), increasing $\Gamma$ drives $\overline{S_A} \to 0$ and saturates $\Delta S_A \to S_A^{\textnormal{uncond}}$, quantifying the complete conversion of trajectory-level quantum entanglement into classical statistical ignorance.

\subsection{Entanglement entropy for hard-core bosons for $L=2$}\label{app:L2_entanglement_entropy}
We now solve analytically for the quasi-steady state $\kett{\tilde{\rho}_{\textnormal{qss}}^{(2)}}$ and evaluate Eq.~\eqref{eq:replica_renyi} for the minimal two-site ($L=2$) hard-core boson chain governed by the projected generator $\mathcal{L}_{\textnormal{HC}}^{(2)} = \mathcal{P}^{(2)}\big(i\mathcal{L}_{H_0}^{(2)} + i\mathcal{L}_{V_0}^{(2)} + \mathcal{L}_{M}^{(2)}\big)\mathcal{P}^{(2)}$, so that Eq.~\eqref{eq:L_replicated_state_equation} reduces to $\kett{\tilde{\rho}^{(2)}(t)} = e^{-t\mathcal{L}_{\textnormal{HC}}^{(2)}}\kett{\tilde{\rho}^{(2)}(0)}$. To simplify notation, we denote the local states on each site by $\ket{0} \equiv \ket{N}$ (the uniform background) and $\ket{1} \equiv \ket{N+1}$ (a single excess hard-core excitation). Within this local two-level subspace, the intra-subspace hopping terms act as $J\hat{a}_1^\dagger \hat{a}_2 \ket{0,1} = J_{\textnormal{eff}}\ket{1,0}$ and $J\hat{a}_2^\dagger \hat{a}_1 \ket{1,0} = J_{\textnormal{eff}}\ket{0,1}$, where $J_{\textnormal{eff}} \equiv (N+1)J$ is the Bose-enhanced hopping amplitude.

Assuming homogeneous parameters $U_1 = U_2 = U$ and $\omega_1 = \omega_2 = \omega$, each single-replica block of the effective Hamiltonian in the basis $\{\ket{0,1}, \ket{1,0}\}$ has identical diagonal energies and off-diagonal hopping matrix elements equal to $J_{\textnormal{eff}}$. Because excitation number is conserved, the diagonal on-site and interaction energies cancel identically across the alternating signs of the four replica blocks in $\mathcal{L}_{H_0}^{(2)}$, leaving only the off-diagonal hopping terms. Meanwhile, in the $16$-dimensional four-replica basis (with each two-bit block labeling the site occupations of replica index $r \in \{1,2,3,4\}$), the measurement dissipator $\mathcal{L}_{M}^{(2)}$ annihilates the two replica-aligned states $\kett{01010101^{(2)}}$ and $\kett{10101010^{(2)}}$ while assigning an eigenvalue $2\Gamma$ to the remaining $14$ configurations.

Imposing the permutation and particle-hole symmetries of $\mathcal{L}_{\textnormal{HC}}^{(2)}$ on the $16$-dimensional state ansatz reduces the eigenvalue problem $\mathcal{L}_{\textnormal{HC}}^{(2)}\kett{\tilde{\rho}_{\textnormal{qss}}^{(2)}} = \alpha\kett{\tilde{\rho}_{\textnormal{qss}}^{(2)}}$ to a single cubic equation:
\begin{equation}
    P(\alpha) \equiv \alpha^3 - 4\Gamma\alpha^2 + 4(4J_{\textnormal{eff}}^2 + \Gamma^2)\alpha - 8\Gamma J_{\textnormal{eff}}^2 = 0.
    \label{eq:cubic_alpha}
\end{equation}
Casting Eq.~\eqref{eq:cubic_alpha} into the depressed form $t^3 + pt + q = 0$ via $\alpha = t + \frac{4\Gamma}{3}$ yields
\begin{equation}
    p = 16J_{\textnormal{eff}}^2 - \frac{4}{3}\Gamma^2, \qquad q = \frac{16}{27}\Gamma^3 + \frac{40}{3}\Gamma J_{\textnormal{eff}}^2.
\end{equation}
Its discriminant is strictly negative for all $J_{\textnormal{eff}}, \Gamma > 0$:
\begin{align}
    \Delta =& -(4p^3 + 27q^2) \nonumber \\
    &= -\left(16384 J_{\textnormal{eff}}^6 + 704 J_{\textnormal{eff}}^4 \Gamma^2 + 768 J_{\textnormal{eff}}^2 \Gamma^4\right) < 0,
\end{align}
guaranteeing a unique real root $\alpha_r$ alongside a complex-conjugate pair $\alpha_\pm$. Explicitly,
\begin{equation}
    \alpha_r = C - \frac{p}{3C} + \frac{4\Gamma}{3}, \qquad C = \sqrt[3]{-\frac{q}{2} + \sqrt{\frac{q^2}{4} + \frac{p^3}{27}}}.
\end{equation}
One can readily verify that $\alpha_r < \mathrm{Re}(\lambda)$ holds strictly against every other eigenvalue of $\mathcal{L}_{\textnormal{HC}}^{(2)}$ for all $J_{\textnormal{eff}}, \Gamma > 0$, uniquely identifying its eigenstate as the quasi-stationary right ground state. Setting the aligned-state amplitude to unity $a=1$, the remaining two independent amplitudes are parameterized solely by $\alpha_r$:
\begin{equation}
    b = -\frac{\alpha_r}{4J_{\textnormal{eff}}}, \qquad c = \frac{1}{\frac{2\Gamma}{\alpha_r} - 1}.
\end{equation}
Explicitly, the unnormalized right ground state $\kett{\tilde{\rho}_{\textnormal{qss}}^{(2)}}$ of $\mathcal{L}_{\textnormal{HC}}^{(2)}$ is
\begin{align}
    \kett{\tilde{\rho}_{\textnormal{qss}}^{(2)}} =& +\kett{01010101} + \kett{10101010}+ ib\kett{10010101} \nonumber \\
    & - ib\kett{01100101} + ib\kett{01011001} \nonumber \\ 
    & - ib\kett{01010110} + ib\kett{01101010}  \nonumber \\
    &-ib\kett{10011010}+ ib\kett{10100110}\nonumber \\
    & - ib\kett{10101001}+ c\kett{10100101} \nonumber \\
    &- c\kett{10011001}+ c\kett{01101001} \nonumber \\
    &+ c\kett{01011010} + c\kett{10010110}\nonumber \\
    & - c\kett{01100110}.
    \label{eq:ground_right}
\end{align}
Because $\mathcal{L}_{\textnormal{HC}}^{(2)}$ is non-Hermitian, biorthogonal normalization requires the right ground state $\kett{\tilde{\rho}_{\textnormal{qss}}^{*(2)}}$ of $\left(\mathcal{L}_{\textnormal{HC}}^{(2)}\right)^\dagger$ \cite{martinvazquez23}, which is obtained from Eq.~\eqref{eq:ground_right} by replacing $ib \to -ib$. The normalization factor is therefore
\begin{equation}
    \mathcal{N} = \sqrt{\braket{\braket{\tilde{\rho}_{\textnormal{qss}}^{*(2)}|\tilde{\rho}_{\textnormal{qss}}^{(2)}}}} = \sqrt{2 - 8b^2 + 6c^2},
\end{equation}
yielding the normalized ground state $\mathcal{N}^{-1}\kett{\tilde{\rho}_{\textnormal{qss}}^{(2)}}$, which agrees with exact numerical diagonalization. Finally, evaluating Eq.~\eqref{eq:replica_renyi} yields the exact $L=2$ conditional second R\'enyi entropy:
\begin{align}
    \tilde{S}_1^{(2)}  =& -\log \frac{\brakett{I^{(2)}}{\mathcal{C}_1}{\tilde{\rho}_{\textnormal{qss}}^{(2)}}}{\braket{\braket{I^{(2)}|{\tilde{\rho}_{\textnormal{qss}}^{(2)}}}}} = \log(1+c) \nonumber \\
    &= \log\left(1 + \frac{1}{\frac{2\Gamma}{\alpha_r(J_{\textnormal{eff}})} - 1}\right).
\end{align}
In the strong-monitoring (quantum Zeno) limit $\Gamma / J_{\textnormal{eff}} \gg 1$, expanding the real root $\alpha_r$ in powers of $J_{\textnormal{eff}}/\Gamma$ gives $\alpha_r \approx \frac{2J_{\textnormal{eff}}^2}{\Gamma}$. Using $\tilde{S}_1^{(2)} = \log(1+c) = -\log\!\left(1 - \frac{\alpha_r}{2\Gamma}\right)$, we obtain $\tilde{S}_1^{(2)} \approx \left(\frac{J_{\textnormal{eff}}}{\Gamma}\right)^2$. Thus, $\tilde{S}_1^{(2)}$ vanishes quadratically as $\Gamma / J_{\textnormal{eff}} \to \infty$, reflecting Zeno localization onto classical Fock configurations, while the leading $(J_{\textnormal{eff}}/\Gamma)^2$ correction captures residual coherence generated by second-order virtual hopping between measurements.

\subsection{Uniform Born-rule Zeno ensemble: Arbitrary $N$ bosons in $L=2$ ($\Gamma \gg (N+1)J$)}
Under true Born-rule ($R \to 1$) monitoring in the Zeno limit, trajectories undergo an unbiased symmetric exclusion process \cite{bauer2017, bernard2018} and explore all accessible Fock configurations uniformly rather than collapsing onto $p_{\mathbf{m}|\mathcal{T}}^2$-biased states. For $L=2$ and $N_T$ excitations, the full Hilbert space has dimension $D = N_T + 1$: for $N_T = 2N$ (even), $D = 2N + 1$ with basis $\{\ket{2N,0}, \dots, \ket{N,N}, \dots, \ket{0,2N}\}$; for $N_T = 2N + 1$ (odd), $D = 2(N+1)$ with basis $\{\ket{2N+1,0}, \dots, \ket{N+1,N}, \ket{N,N+1}, \dots, \ket{0,2N+1}\}$. Taking the uniformly weighted reference state in the zero-decay subspace of $i\mathcal{L}_{H_0}^{(2)} + \mathcal{L}_M^{(2)}$,
\begin{align}
    \kett{\rho_{\text{unif}}^{(0)}} = \sum_{\mathbf{n}_i \in \mathcal{P}} \ket{\mathbf{n}_i}^{\otimes 4},
\end{align}
(where any overall normalization prefactor cancels in the purity ratio) and expanding to second order in $J$ yields the late-time ($t \gg \tau_{\textnormal{sub}}$) Zeno-limit second R\'enyi entropies:
\begin{align}
    \tilde{S}_{A=1}^{\text{even},(2)} &\approx \frac{16}{2N+1}\sum_{n=1}^N \frac{(N+n)(N-n+1)J^2}{(2n-1)^2 U^2 + 4\Gamma^2}, \\
    \tilde{S}_{A=1}^{\text{odd},(2)} &\approx \frac{4}{N+1}\left[2\sum_{n=1}^N \frac{(N+n+1)(N-n+1)J^2}{(2n)^2 U^2 + 4\Gamma^2} \right. \nonumber \\
    &\phantom{\approx \frac{4}{N+1}[2\sum_{n=1}^N}\left.+ \frac{(N+1)^2 J^2}{4\Gamma^2}\right].
    \label{eq:Entanglement_L2_N}
\end{align}
By contrast, within the prethermal hard-core subspace $\mathcal{P} = \{\ket{N+1,N}, \ket{N,N+1}\}$ ($\tau_{\textnormal{rel}} \ll t \ll \tau_{\textnormal{sub}}$),
\begin{align}
    \tilde{S}_{A=1}^{\text{HC}} \approx \frac{(N+1)^2 J^2}{\Gamma^2}.
\end{align}
For $|U| \gg \Gamma \gg (N+1)J$, the off-resonant terms in $\tilde{S}_{A=1}^{\text{odd},(2)}$ are suppressed by $\mathcal{O}(\Gamma^2/U^2)$, leaving $\tilde{S}_{A=1}^{\text{odd},(2)} \approx \frac{(N+1)J^2}{\Gamma^2} = \tilde{S}_{A=1}^{\text{HC}}/(N+1)$. This $(N+1)^{-1}$ suppression factor has a direct physical origin in late-time ($t \gg \tau_{\textnormal{sub}}$) Hilbert-space dilution. Because measurement-assisted inter-subspace transition rates are symmetric ($\gamma_{a\to b} = \gamma_{b\to a}$), at asymptotically long times $t \gg \tau_{\textnormal{sub}}$ the Born-rule trajectory ensemble relaxes to a uniform distribution \cite{bauer2017, bernard2018} over the entire $N_T = 2N+1$ Hilbert space of dimension $D = 2(N+1)$, even when $|U| \gg \Gamma$. Consequently, only a $2/D = (N+1)^{-1}$ fraction of the stationary statistical weight remains inside the resonant $\mathcal{P}$-subspace doublet $\{\ket{N+1,N}, \ket{N,N+1}\}$, whereas virtual hopping from all remaining $2N$ off-resonant Fock states is suppressed by the anharmonicity gap $|U| \gg \Gamma$, reducing the asymptotic steady-state entanglement to $\tilde{S}_{A=1}^{\text{odd},(2)} \approx (N+1)J^2/\Gamma^2$. By contrast, within the prethermal window $\tau_{\textnormal{rel}} \ll t \ll \tau_{\textnormal{sub}}$, leakage out of $\mathcal{P}$ is negligible; all probability weight stays confined to the resonant doublet, yielding the unattenuated hard-core scaling $\tilde{S}_{A=1}^{\text{HC}} \approx (N+1)^2 J^2/\Gamma^2$.

\subsection{Hard-core bosons for arbitrary $L$ in the Zeno limit}
We can easily obtain a similar result for the hard-core bosons model for arbitrary chain length $L$, where the strong-monitoring limit ($\Gamma \gg J_{\textnormal{eff}}$) can be evaluated perturbatively at second order in $J_{\textnormal{eff}}/\Gamma$ \cite{martinvazquez23}. For half-filled hard-core bosons in $\mathcal{P}$ ($D = \binom{L}{L/2}$), the total number of active nearest-neighbor hopping channels summed over all configurations is $N_{\text{jumps}} = \frac{L}{2}\binom{L}{L/2}$, of which $N_{\text{cross}} = \frac{L}{2(L-1)}\binom{L}{L/2}$ cross the central bipartition cut between sites $L/2$ and $L/2 + 1$.

Evaluating the second-order perturbative correction on the uniform Born-rule Zeno stationary ensemble $\kett{\rho_{\text{unif}}^{(0)}} = \sum_{\mathbf{n}_i \in D} \ket{\mathbf{n}_i}^{\otimes 4}$ gives $\braket{\braket{I^{(2)}|\rho_{\text{unif}}^{(0)}}} = \brakett{I^{(2)}}{\mathcal{C}_A}{\rho_{\text{unif}}^{(0)}} = D$. At second order, the normalization receives contributions from all active hops in replica pairs $(1,2)$ or $(3,4)$, yielding $\braket{\braket{I^{(2)}|\rho_{\text{unif}}^{(2)}}} = \frac{4 J_{\textnormal{eff}}^2}{(2\Gamma)^2} N_{\text{jumps}} = \frac{J_{\textnormal{eff}}^2}{\Gamma^2} N_{\text{jumps}}$. Under the subsystem swap $\mathcal{C}_A$ on $A = [1, L/2]$, only hops that do not cross the bipartition cut survive the trace (hops strictly inside $B$ via the replica pairings $(1,2)$ and $(3,4)$, and hops strictly inside $A$ via the swapped pairings $(1,4)$ and $(2,3)$), giving $\brakett{I^{(2)}}{\mathcal{C}_A}{\rho_{\text{unif}}^{(2)}} = \frac{J_{\textnormal{eff}}^2}{\Gamma^2}(N_{\text{jumps}} - N_{\text{cross}})$. Taking the negative logarithm of the purity ratio yields the area-law scaling
\begin{align}
    \tilde{S}_{A=[1,L/2]}^{(2)} \approx \frac{L}{2(L-1)}\left(\frac{J_{\textnormal{eff}}}{\Gamma}\right)^2 \underset{L \to \infty}{\longrightarrow} \frac{1}{2}\left(\frac{J_{\textnormal{eff}}}{\Gamma}\right)^2.
\end{align}
To contrast this physical Born-rule result with the unnormalized $R=2$ replica ensemble, note that the strict lowest-lying right eigenstate of $\mathcal{L}_{\textnormal{HC}}^{(2)}$ minimizes the perturbative decay penalty by minimizing the number of active hopping bonds, collapsing onto the symmetric single-domain-wall superposition $\kett{\tilde{\rho}_{\textnormal{qss}}^{(2)}} \propto \kett{\mathbf{1}_{L/2}\mathbf{0}_{L/2}^{(2)}} + \kett{\mathbf{0}_{L/2}\mathbf{1}_{L/2}^{(2)}}$. Because the central cut bond is always active in this state ($N_{\text{cross}}/D = 1$), it yields $\tilde{S}_{A=[1,L/2]}^{(2)} \approx (J_{\textnormal{eff}}/\Gamma)^2$ for all $L$, a factor of $2$ larger than the uniform Born-rule ensemble as $L \to \infty$. Similarly, in the full bosonic Hilbert space (for $\Gamma \gg NJ, |U|$ and $L \ge 4$), the strict $R=2$ ground state bunches all $N_T$ excitations onto a single edge site, $\kett{\tilde{\rho}_{\textnormal{ss}}^{(2)}} \propto \kett{N_T,0,\dots,0^{(2)}} + \kett{0,\dots,0,N_T^{(2)}}$, whose sole active edge bond does not cross the central cut, giving $\tilde{S}_{A=[1,L/2]}^{(2)} \approx 0$ at second order. Both the single-domain-wall collapse in $\mathcal{P}$ and the edge-site bunching in the full space are direct artifacts of the $p_{\mathbf{m}|\mathcal{T}}^2$ trajectory weighting in $\mathcal{L}^{(2)}$, which exponentially favors configurations with fewer active hopping bonds (and thus higher measurement-survival probabilities) rather than the uniform density distribution of physical Born-rule ($R \to 1$) trajectories.

\section{Jordan-Wigner transformation}\label{app:JW_transformation}
The Jordan-Wigner (JW) transformation establishes an exact mapping between one-dimensional hard-core bosons and spinless free fermions by attaching a nonlocal parity string to the particle creation and annihilation operators \cite{jordan1928}. Within the local two-level subspace $\{\ket{0}\equiv\ket{N}, \ket{1}\equiv\ket{N+1}\}$ of excess excitations atop the uniform background $N$, the projected hard-core raising and lowering operators $\hat{a}_j^\dagger, \hat{a}_j$ (denoted $\hat{\alpha}_j^\dagger, \hat{\alpha}_j$ in the main text) map onto canonical fermionic operators $\hat{c}_j^\dagger, \hat{c}_j$ via
\begin{equation}
    \hat{a}_j^\dagger = \hat{c}_j^\dagger \exp\!\left(i\pi \sum_{l<j} \hat{n}_l\right), \qquad \hat{a}_j = \exp\!\left(-i\pi \sum_{l<j} \hat{n}_l\right) \hat{c}_j,
\end{equation}
where $\hat{n}_l = \hat{a}_l^\dagger \hat{a}_l = \hat{c}_l^\dagger \hat{c}_l \in \{0,1\}$ counts the local excess excitation number (corresponding to total site occupation $N + \hat{n}_l$). Because the diagonal phase strings cancel identically on each site, local occupation numbers coincide in both representations ($\hat{n}_j^{\mathrm{HCB}} = \hat{n}_j^{\mathrm{fermion}}$). On an open chain, nearest-neighbor tunneling transforms locally without boundary parity terms as $\hat{a}_j^\dagger \hat{a}_{j+1} + \text{H.c.} = \hat{c}_j^\dagger \hat{c}_{j+1} + \text{H.c.}$, mapping the effective hard-core kinetic Hamiltonian onto a free-fermion tight-binding model with hopping amplitude $J_{\textnormal{eff}} = (N+1)J$. Moreover, because the local occupation measurement projectors $\hat{P}_{j,n}$ depend solely on site densities and therefore commute with the diagonal JW strings, the quantum-trajectory evolution of the monitored hard-core bosons maps directly onto continuously monitored spinless free fermions, allowing trajectory statistics to be simulated and analyzed using fermionic Gaussian states \cite{alberton2021, poboiko2023}.

This equivalence is exact when evaluating the bipartite entanglement entropy of a single contiguous subsystem $A = [1, L_A]$ anchored at the chain boundary \cite{vidal2003, kormos2014}. For any site $j \in A$, every site $l < j$ appearing in the JW string $\exp\!\left(i\pi \sum_{l<j} \hat{n}_l\right)$ lies strictly inside $A$. Consequently, the mapping between bosonic and fermionic operators within region $A$ is implemented by a local unitary operator $\hat{U}_A$ supported exclusively on $\mathcal{H}_A$. Along each individual trajectory $m$, the reduced density matrix transforms via unitary conjugation as $\hat{\rho}_{m,A}^{\mathrm{HCB}} = \hat{U}_A \hat{\rho}_{m,A}^{\mathrm{fermion}} \hat{U}_A^\dagger$. Because unitary transformations leave the eigenvalue spectrum invariant, the entanglement spectrum of $\hat{\rho}_{m,A}$, and hence all R\'enyi entropies $S_A^{(n)}$, including the second R\'enyi entropy $S_A^{(2)}$ in Eq.~\eqref{eq:replica_renyi}, are identically preserved both trajectory-by-trajectory and upon ensemble averaging \cite{kormos2014}. The JW string is thus completely invisible to the entanglement spectrum of a contiguous boundary block.

By contrast, this spectral equivalence breaks down for disjoint subsystems or for nonlocal observables that intersect the JW string \cite{fagotti2010}. When subsystem $A = A_1 \cup A_2$ consists of two disconnected intervals separated by a bulk region $B$, the JW string connecting $A_1$ to $A_2$ traverses $B$. The transformation can no longer be factorized into independent local unitaries $\hat{U}_A \otimes \hat{U}_B$, so $\hat{\rho}_{m,A}^{\mathrm{HCB}}$ and $\hat{\rho}_{m,A}^{\mathrm{fermion}}$ acquire distinct entanglement spectra \cite{fagotti2010}. Consequently, while single-block bipartite entanglement entropies $S_A^{(n)}$ coincide identically between hard-core bosons and spinless fermions, multi-interval entanglement and off-diagonal two-site correlators $\langle \hat{a}_i^\dagger \hat{a}_j \rangle$ depend explicitly on the nonlocal parity string $\prod_{l=i+1}^{j-1}(1 - 2\hat{n}_l)$. Unlike zero-temperature ground states where Luttinger-liquid phase coherence produces algebraic decay \cite{vaidya1979, cazalilla11}, in highly excited monitored trajectories random local density fluctuations across $B$ generically suppress this parity string exponentially with distance $|i-j|$.

Finally, these results complement earlier numerical studies of the dissipative Bose-Hubbard model at low fillings with controllable two-body losses~\cite{goto2020}, where suppressing double occupancy via strong interactions or a Zeno-induced blockade similarly projects the evolution onto an effective hard-core boson subspace to protect trajectory entanglement. In our setting, however, continuous on-site occupation monitoring persists within the emergent hard-core subspace, giving rise to a logarithmic-to-area-law crossover rather than a Zeno revival, while macroscopic background occupations Bose-enhance the intra-subspace hopping $J_{\textnormal{eff}} = (N+1)J$ to exponentially extend the weakly monitored logarithmic regime.

\newpage 

\bibliography{references}

\end{document}